\documentclass[11pt,a4paper]{article}
\usepackage[T1]{fontenc}
\usepackage[utf8]{inputenc}
\usepackage{lmodern,microtype,amsmath,amssymb,booktabs,graphicx,float}
\usepackage[margin=23mm]{geometry}
\usepackage[font=small,labelfont=bf]{caption}
\usepackage{tabularx,enumitem}
\usepackage{parskip}
\usepackage{titlesec}
\titlespacing*{\paragraph}{0pt}{1.5ex plus 0.5ex minus 0.2ex}{0.4em}
\setlist{itemsep=2pt,topsep=4pt}
\usepackage[hidelinks]{hyperref}
\graphicspath{{figures/}}
\newcommand{\panel}[3]{\begin{figure}[H]\centering\includegraphics[width=\linewidth,height=#1,keepaspectratio]{#2}\caption{#3}\end{figure}}
\newcommand{\Rey}{\mathrm{Re}}
\newcommand{\avg}[1]{\left\langle #1\right\rangle}
\title{How physically faithful are generative models\\ of turbulent scalar transport over an open cavity?}
\author{Olga Majlingová\\\small Department of Technical Mathematics, CTU in Prague \\\small olga.majlingova@fs.cvut.cz
}
\date{}
\begin{document}
    \maketitle
    \begin{center}
     \begin{minipage}{.9\linewidth}
     \small
     \centerline{\bf Abstract}
We use repeated large-eddy simulations (LES) of passive scalar transport over an open cavity 
to assess how much velocity observations improve concentration estimates and which properties 
of a generated field escape cellwise evaluation. 
Across 16 prescribed flow inputs, 
the continuous ranked probability scores (CRPS) of residual diffusion 
and a directly trained ensemble are 1.087 and 1.091 times the estimated conditional reference. 
The conditional reference estimates the minimum expected CRPS
attainable given the prescribed inputs.
It is obtained from repeated LES realizations with independent
inflow perturbations.
The paired difference relative to diffusion is $+0.38$\,\% (95\,\% bootstrap interval $-0.32$ to $+1.14$\,\%). 
In the same interior regions, where the 95\,\% 
interval for their CRPS difference includes zero, 
the~direct ensemble's streamwise variogram score is 47\,\% higher in the channel 
and 28\,\% higher in~the~cavity. 
In a separate in-distribution test, 
observing the current and three earlier velocity fields reduces concentration CRPS by 70.1\,\%.\linebreak
For a joint velocity--concentration generator, 
calibrating marginal spreads raises the ratio of resolved vertical fluctuation flux to LES at the cavity mouth from 0.56 to 1.02. 
Excess velocity variance compensates for weak velocity--concentration correlation. 
The mean flux profile improves, but an upward discrepancy persists at the upstream edge 
after simultaneous adjustment across positions and times. 
The empirical local error increases after calibration and depends on ensemble size. 
Comparable cellwise scores therefore do not imply comparable physical structure; 
evaluating transport requires information about spatial dependence and the averaging scale.
\end{minipage}
\end{center}
\medskip
\section{Introduction}
A scalar released into a channel travels rapidly along the main stream. 
A fraction crosses the shear layer over a cavity, recirculates, and returns to the channel later. 
The same geometry therefore tests two abilities of a model: 
following a plume downstream and predicting exchange with a slowly filling region. 
Because the scalar is passive, changing its inlet profile leaves the velocity unchanged. 
This gives us a control experiment that is difficult to arrange 
when the transported quantity feeds back on the flow.

Consider a predicted plume displaced from the simulated one. 
An unobserved inflow fluctuation could have moved it. 
Alternatively, the model could generate the wrong spatial structure 
even if it predicts the concentration distribution at every cell correctly. 
To separate these possibilities, 
we vary what the model observes and what we measure in its output.

We ask three questions.
\begin{itemize}
\item[(A)] How close can a predictor come to the conditional score estimated from repeated simulations? 
\item[(B)] How much does access to current and prior velocity fields help reconstruct concentration?
\item[(C)] When velocity and concentration are generated together, 
does a plausible average flux imply that the model reproduces the fluctuations carrying it?
\end{itemize}

\clearpage

\subsection{Related work}
\paragraph{Transport and operator learning.}
Passive scalar fluctuations indicate advection and
mixing~\cite{warhaft2000}.
In an open cavity, the shear layer separates the through-flow from a recirculating region~\cite{rowley2006}.\linebreak
These two regions provide a useful test of a surrogate 
because an error averaged over the channel may conceal inaccurate exchange with the cavity. 
Operator learning methods such as DeepONet and the Fourier neural operator 
map input functions to solution fields~\cite{lu2021,li2021}. 
In Appendix~\ref{sec:fixed} we construct the full discrete operator for a fixed flow. 
This allows testing superposition independently of the network choice.

\paragraph{Conditional generation.}
Diffusion models generate fields by successive denoising~\cite{ho2020,karras2022}. 
Work on three-dimensional turbulence generation, conditional fluid statistics, 
and reconstruction from sparse measurements illustrates different choices of conditioning information~\cite{lienen2024,raonic2026,du2024}. 
Autoregressive models propagate a state in time~\cite{kohl2026}. 
Here the predictor receives the requested snapshot time. 
This makes its errors at late times interpretable without accumulated rollout error, 
but a draw at one time carries no guarantee of consistency with a draw at another.

\paragraph{What a probabilistic score measures.}
Ensemble forecasting distinguishes the predictive distribution from the single outcome against which it is verified~\cite{leutbecher2008,gneiting2007}. 
Fair ensemble scores correct a finite-member effect when the members are independent draws~\cite{ferro2014}. 
Direct optimization of proper scores also offers a route to fast sampling~\cite{bulte2025}. 
We compare a directly trained ensemble with diffusion of the residual around a predicted mean, 
an approach used in atmospheric downscaling~\cite{mardani2025}.\linebreak 
Our comparison asks whether similar cellwise skill survives switching the diagnostic to spatial increments or spectra.

\paragraph{Transport as a joint diagnostic.}
A scalar flux depends on paired velocity and concentration fluctuations.
A generator may reproduce both one-point distributions while pairing high concentration with the wrong velocity. 
Conversely, errors in the two fluctuation amplitudes and in their correlation can cancel in the flux.
We examine all three factors on the same realizations.\linebreak
This links the statistical question of dependence to a physical quantity at the channel-cavity interface.

\subsection{Scope and controls}
Our reference is the distribution of accepted realizations of one numerical simulator.
We compare fitted generators on common inputs and use repeated simulations 
to estimate variation due to unobserved forcing. 
The tests concern a stored mid-plane at specified times.

Two start-up experiments establish what changes when the flow is prescribed. 
For one fixed velocity history, 98 responses reproduce independent scalar simulations with median relative error $2.9\times10^{-7}$ (Appendix~\ref{sec:fixed}). 
When the inlet varies, the final median concentration anomaly error rises from 0.026 in distribution to 0.302 at greater Reynolds numbers (Appendix~\ref{app:variable}). 
Appendix~\ref{app:bridge} examines weaker turbulent forcing. 
The experiments differ in forcing, diffusivity relative to viscosity, 
spanwise boundaries, and Reynolds-number convention. 
They provide separate controls and cannot isolate a causal effect of increasing turbulence.

\clearpage

\section{Physical model and LES reference}
\subsection{What is observed on the plane}\label{sec:observed}
Away from imposed sources, the concentration satisfies the following equation in the incompressible limit,
\[
 \partial_t C+\mathbf u\cdot\nabla C=\nabla\cdot(D_{\rm eff}\nabla C).
\]
Here $C$ is concentration, 
$\mathbf u$ is the three-dimensional velocity 
and $D_{\rm eff}$ is the molecular diffusivity plus any subgrid contribution. 
The scalar does not enter the momentum equation. 
We prescribe the inlet concentration, impose zero normal scalar flux at solid walls, and start the scalar from zero. 
The flow solver uses a D3Q27 lattice Boltzmann scheme with cumulant collision~\cite{geier2015}.

\panel{58mm}{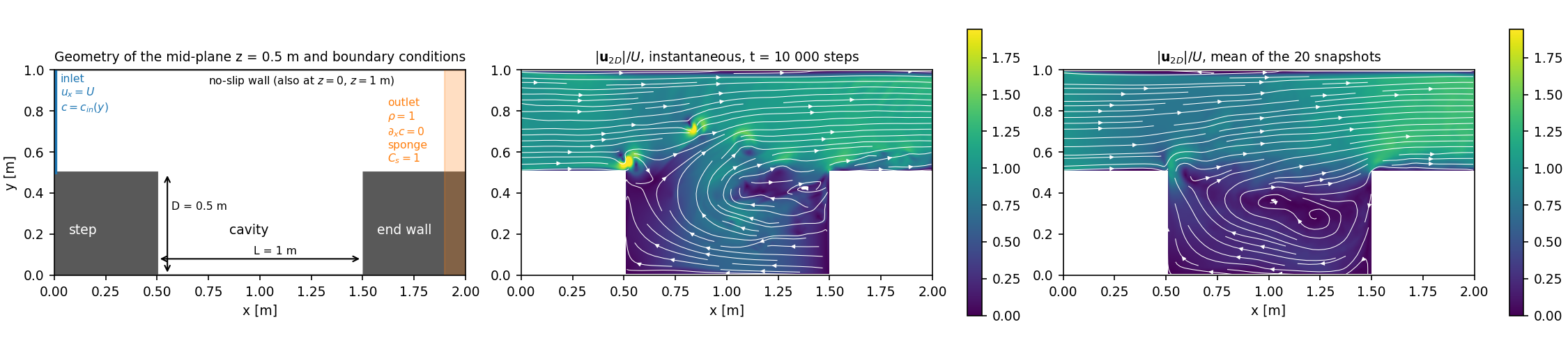}
{Fixed-flow configuration. 
The stored plane and its boundaries (left), speed and streamlines at 10,000 lattice steps (center), 
and the average over the 20 stored times (right). 
The short average illustrates recirculation during start-up.
\label{panel1}}

Figure~\ref{panel1} illustrates the difference between an instantaneous field and a short-time average.
The~stored plane is a section through a volume. In the incompressible limit,
\[
 \partial_x u_x+\partial_y u_y=-\partial_z u_z .
\]
The right-hand side can be appreciable even when the velocity normal to the plane is small.
A~corresponding term enters the transport equation. 
Writing $\nabla_\parallel$ for the gradient within the plane gives
\[
 \partial_t C+\mathbf u_\parallel\cdot\nabla_\parallel C
 =\nabla_\parallel\cdot(D_{\rm eff}\nabla_\parallel C)
 +\underbrace{\partial_z(D_{\rm eff}\partial_z C)-u_z\partial_z C}_{\text{unobserved normal transport}} .
\]
Even a measurement of $u_z$ on the plane does not supply the scalar derivatives in this term. 
This is one reason to distinguish a prescribed three-dimensional history from a few observed velocity slices.

In the fixed-flow records, the mean absolute in-plane divergence divided by the mean of 
$|\partial_xu_x|+|\partial_yu_y|$ ranges from 0.32 to 0.60. 
The diagnostic uses central differences at cells with four fluid neighbors. 
Enforcing a two-dimensional divergence constraint on these fields 
would suppress a contribution allowed by the three-dimensional equations. 
The solver's weak compressibility also limits a~literal interpretation of the incompressible identity.

\subsection{Turbulent inflow and sampling}\label{sec:inflow}
The stored plane has $400\times200$ cells. 
The span is periodic over 64 cells. 
In lattice units, the viscosity is $8\times10^{-4}$, and the molecular diffusivity is 0.01. 
The core covers approximately $2750\leq\Rey\leq7340$.
Here $\Rey=U_b H/\nu$ varies with the bulk velocity $U_b$ at fixed $H=98$ and viscosity. 
We prescribe 32 random Fourier modes, tapered at the walls, with rms fluctuations of $0.08U_b$. 
We use large-eddy simulation (LES) with $C_s=0.1$ and turbulent Schmidt number 0.7. 
An additional 64-cell buffer lies downstream of the stored window. 
After spin-up, the scalar evolves over three flow-throughs. 
Snapshot $K=0,\ldots,59$ corresponds approximately to $(K+1)20/98$ in units of $H/U_b$. 
The molecular Schmidt number is 0.08, which limits transfer of the results to weakly diffusing tracers.

\subsection{Numerical transport and acceptance of the turbulent data}
The flow is computed with PeriodicShiftLBM~\cite{muller2026,psl_code}, used without modification. 
Its Smagorinsky model~\cite{smagorinsky1963} supplies the eddy viscosity $\nu_t$. 
The scalar module was written for this dataset on top of the same lattice and streaming. 
With density $\rho$, its D3Q7 two-relaxation-time scheme~\cite{ginzburg2005,zhang2011}, 
with magic parameter $1/4$, transports $q=\rho C$ according to
\[
 \partial_t q+\nabla\cdot(q\mathbf u)
 =\nabla\cdot\big[(D+\nu_t/\mathrm{Sc}_t)\nabla q\big].
\]
The reported concentration is $q/\rho$. 
Neglecting fluctuations in density at low Mach number gives the~concentration equation in Section~\ref{sec:observed} 
with $D_{\rm eff}=D+\nu_t/\mathrm{Sc}_t$. 
The scalar is introduced after two flow-through times. 
At the outlet, beyond the 64-cell absorbing buffer, 
the unknown incoming scalar population is reconstructed from the local equilibrium.

\paragraph{Input design.}
A scrambled Sobol' sequence~\cite{sobol1967,owen1998} supplies 1,024 core configurations, 
spanning seven velocity and seven concentration families. 
Each flow carries eight scalars with distinct inputs. 
The design assigns 25\,\% of scalar cases to no source, 
45\,\% to a~channel source, and 30\,\% to a~cavity source. 
For distance $d$ from a spherical source centered on the plane and radius $r$ between 3 and 8 cells, 
the~source applies the update
\[
 C\ \leftarrow\ \max\{C,\tfrac12[1-\tanh((d-r)/0.8)]\}.
\]
This update leaves a stronger incoming plume unchanged.
Although the scalar is still passive, the~maximum operation breaks the superposition argument for source-bearing cases.

Core acceptance requires temporal variation of streamwise velocity and appreciable spanwise motion. 
The ratios of the mean temporal standard deviation of $u_x$ 
and the mean absolute $u_z$ to the mean absolute $u_x$ must reach 0.15 and 0.04, respectively. 
Scalar extrema must lie in $[-0.05,1.15]$ with the 0.1st and 99.9th percentiles within $[-0.01,1.03]$. 
At least four scalars must pass. Of 1,024 flows, 1,006 were accepted, yielding 8,046 accepted scalars. 
All 18 rejected flows have $U_b<0.04$. 
This selection affects the lower end of the range. 

\paragraph{Population represented by the data.}
Set $Q=1$ to accept the flow and scalar under the applicable checks. 
Throughout the core analysis, $P(\cdot\mid b)$ denotes $P(\cdot\mid b,Q=1)$, where $b$ collects prescribed conditions. 
Acceptance depends on the simulated fields. 
The~distribution of~retained seeds may therefore differ from the starting random forcing distribution, especially at~low bulk velocity. 
The same qualification applies to repeated-input estimates. 
The supplementary transition experiment uses a different acceptance rule.

\clearpage

\section{Prediction, reconstruction and joint generation}
\subsection{Sampling units and tasks}
The distributed core~\cite{dataset} contains 6,996 scalar runs after withholding 1,050 sine-family profiles outside the selected test flows. 
The split assigns entire flow realizations to training, validation, or testing. 
Within testing, the sine profiles form a separate scalar subset with shared velocity fields. 
In total, 5,052 scalar runs in 739 flows train the model, and 640 runs in 92 flows form the validation set.

\begin{table}[H]\centering\small
\begin{tabularx}{\linewidth}{@{}lrX@{}}\toprule
Evaluation subset & Runs & Purpose\\\midrule
In distribution & 200 & Prescribed inputs within the usual range\\
Withheld family & 98 & Sine profiles on test flows\\
Higher Reynolds numbers & 100 & Faster flow, $\Rey$ from 6,738 to 7,342\\
Repeated inputs & 110 & Variation across seeds for 16 flow configurations\\
Validation & 100 & Development and spread calibration\\
\bottomrule
\end{tabularx}
\caption{A run denotes a scalar input attached to a flow. Subsets overlap. In particular, 35 scalar runs occur in both the first and fourth rows. We do not pool these scores.}
\end{table}

Let $b$ include the inlet velocity and concentration profiles, bulk velocity, source parameters or absence of a source, geometry and requested time. 
Let $V$ denote observed velocity slices. 
The~turbulent forward tasks target
\[
 \mathrm{A}:\ P(C\mid b),\qquad
 \mathrm{B}:\ P(C\mid b,V),\qquad
 \mathrm{C}:\ P(C,u_x,u_y,u_z\mid b).
\]
At the six evaluation times, $V$ comprises measurements of all three velocity components on the~stored plane at the target time and at three earlier times. 
Task B is a simultaneous reconstruction.\linebreak
The comparison with A measures the combined benefit of those observations for the fitted models. 
It cannot separate the value of the current slice from that of the preceding slices. 
Task C draws a~joint field at a requested time. 
Separate draws at different times do not define a trajectory.

\subsection{Fair ensemble scoring}
At each fluid cell, let $x_1,\ldots,x_M$ be predicted samples and $y$ the simulated value.
The fair continuous ranked probability score (CRPS)~\cite{gneiting2007,ferro2014} is
\[
 S_F=\frac{1}{M}\sum_i|x_i-y|-
 \frac{1}{M(M-1)}\sum_{i<j}|x_i-x_j|.
\]
For independent draws from the true conditional law, its expectation is $\tfrac12\mathbb E|Y-Y'|$ for independent realizations $Y,Y'$. This identity makes the repeated simulations a direct reference for the model score.
To see why, let $X,X'$ be independent forecasts from $F$, independent of the target $Y$ given the inputs. 
The expectation of the first term is $\mathbb E|X-Y|$. 
There are $M(M-1)/2$ distinct pairs in the second term, so its expectation is $\tfrac12\mathbb E|X-X'|$. 
If $F$ is the target law, the two absolute differences have the same expectation. 
For correlated members, this argument does not in general apply. 
The~main forward benchmark evaluates eight model draws per case and averages the cellwise scores over fluid cells.
\clearpage

\subsection{Estimating the attainable score}
For a scalar run at one snapshot and cell, write the accepted realizations as $y_1,\ldots,y_n$. 
The design retained 105 of 112 additional flow realizations across the 16 inputs. Including each original test realization gives $n=4$ to 8, depending on the flow input.
Holding out each observation once yields
\[
 \widehat L_n=\frac1n\sum_{i=1}^{n}S_F(\{y_j:j\ne i\},y_i)
 =\frac{1}{n(n-1)}\sum_{i<j}|y_i-y_j|.
\]
For the last equality, each unordered pair contributes twice to the target term and appears in~$n-2$ held-out ensembles in the correction term. 
The expression is half the mean pairwise absolute difference. 
Its interpretation as the attainable expected score assumes independent, identically distributed accepted realizations conditional on the inputs.

We use zero-based snapshots 4, 9, 19, 29, 39 and 59. 
We average over fluid cells and then equally over 4,968 realization--snapshot targets. 
We score the model ensemble against the same targets. 
The reported ratio divides the two pooled means, so inputs with more targets contribute more. 
We estimate percentile intervals from 10,000 bootstrap samples~\cite{efron1993}. 
Each sample draws with replacement from the 16 flow inputs and retains all scalar runs, realizations, and times of each selected input. 
The estimated concentration floor is 0.0147 (95\,\% bootstrap interval 0.0133--0.0164). This estimate applies to predictions conditioned on the prescribed inputs alone. 
Observing the~actual velocity changes the conditional law.

\paragraph{Which uncertainty is being estimated?}
Let $G_b(z)=P(C\le z\mid b)$ be the true conditional distribution function at one cell 
and $F_b$ a forecast. 
The population CRPS integrates squared error for the binary events $C\le z$. 
Applying the conditional mean-square decomposition at each threshold gives
\[
 \mathbb E[\mathrm{CRPS}(F_b,C)\mid b]
 =\underbrace{\int G_b(z)[1-G_b(z)]\,dz}_{L(b)}
 +\int [F_b(z)-G_b(z)]^2\,dz .
\]
This identity explains why an accurate forecast still incurs positive expected loss 
where the~conditional law is dispersed. 
It also shows precisely what the marginal score leaves unspecified: 
dependence between different cells never appears in the integral.

\paragraph{Why task B needs its own reference.}
Let $G_{b,V}$ denote the distribution after observing velocity. 
The law of total variance for each threshold gives
\[
 L(b)-\mathbb E[L(b,V)\mid b]
 =\int \mathrm{Var}\!\left[G_{b,V}(z)\mid b\right]dz\ \ge 0.
\]
Thus added velocity information can lower the attainable expected score. 
Repeating the inlet seed experiment changes $V$ itself. 
It cannot provide repeated samples conditional on a fixed $V$. 
We use the repeated-input floor for task A and for the concentration marginal of task C only. 
An~observed difference between trained models also includes approximation and calibration errors.
\clearpage

\section{Task A: predicting concentration from prescribed inputs}
\subsection{Residual diffusion}
In task A, the condition $b$ comprises the inlet profiles, bulk velocity, source parameters, geometry and time. 
A U-Net~\cite{ronneberger2015} estimates the conditional mean $\mu(b)$ by masked squared error. 
Following residual diffusion approaches~\cite{mardani2025,karras2022}, 
a second U-Net samples standardized residuals $r$ given the inputs and the estimated mean. We reconstruct
$\widehat x=\mu(b)+\gamma s_r r$ 
using a residual scale $s_r$ estimated on validation data. 
Each network uses widths 64, 128, 256 and 256 with attention at the two coarsest resolutions. 
Validation selects the first of eight regression epochs. 
Residual training runs for 20 epochs, and sampling uses 24 Heun steps. 
We use $\gamma=1$ for A. 
Validation selects 1.45 for B and $(1.15,1.60,1.60,1.10)$ for $(C,u_x,u_y,u_z)$ in C. 
The comparison thus includes task-specific calibration.

The six spatial channels encode the fluid mask, 
both inlet profiles repeated along the streamwise direction, 
the source footprint, and two coordinates. 
The global inputs are time, $U_b$, source radius, and a presence flag. 
During training, we clip concentration to $[0,1]$ and transform it to $2C-1$. 
Solid cells are masked from the loss and the noise. 
Evaluation uses the stored concentration, including small numerical overshoots.

The regression stage uses AdamW~\cite{loshchilov2019} with a batch size of 32 and a base learning rate of $2\times10^{-4}$.\linebreak
For residual diffusion, $\sigma_{\rm data}=1$ and $\ln\sigma\sim\mathcal N(-1.2,1.2^2)$. Training drops conditioning with probability 0.1 and uses an exponential moving average of weights with decay capped at 0.999.\linebreak
Together, the two stages require about 29 H100 GPU-hours per task.

\begin{table}[H]\centering\small
\begin{tabular}{lcccc}\toprule
& In distribution & New profiles & Higher Re & Ratio to floor\\\midrule
Climatology & 0.1048 & 0.0850 & 0.1076 & 7.06\\
Nearest inputs & 0.0446 & 0.0646 & 0.0470 & 2.91\\
Regression & 0.0259 & 0.0299 & 0.0316 & 1.57\\
Residual diffusion & 0.0180 & 0.0208 & 0.0222 & 1.09\\\bottomrule
\end{tabular}
\caption{Task A. Climatology samples training fields at the same time. 
The analog ensemble takes the~eight nearest training inputs. 
Regression repeats the estimated mean eight times. 
The first three columns are mean fair CRPS. 
The last uses only repeated inputs. 
For residual diffusion, the repeated-input score is 0.0160, and the ratio has a 95\,\% bootstrap interval of 1.06--1.12.}
\end{table}

In distribution, the task A skill against climatology is $1-0.0180/0.1048\approx0.828$. 
On the repeated inputs, the pooled score is 0.016021, and the estimated floor is 0.014738. 
Their ratio, 1.0870, describes the score relative to the reference for these inputs. 
It does not measure percentage error in the field. 
The bootstrap interval captures variation across selected inputs and excludes retraining variability.

The deterministic predictor has a slightly lower root-mean-square error (RMSE) 
than the mean of~eight diffusion samples (0.052 versus 0.054). 
However, its CRPS is higher (0.0259 versus 0.0180). 
This difference is consistent with the objectives. 
Squared error rewards estimation of~the~conditional mean, 
while CRPS rewards the full marginal law. 
A finite ensemble mean also carries sampling variation.

The pooled excess score is $0.016021-0.014738=0.001283$. 
Both the estimate and its uncertainty depend on how the 16 inputs are weighted. 
A ratio of pooled scores does not describe the distribution of the 16 individual ratios.
\clearpage
\subsection{How representative is the pooled score?}
For each flow input $g$, let $S_g$ and $L_g$ denote the mean model score
 and reference over its $N_g$ realization--snapshot targets. 
Three summaries answer different questions. 
Weighting by targets gives $\sum_g N_g S_g/\sum_g N_g L_g$. 
Giving each flow the same weight before division gives $\sum_g S_g/\sum_g L_g$. 
Averaging $R_g=S_g/L_g$ gives equal weighting to relative discrepancies even when the reference is small. 
We also examine $\Delta_g=S_g-L_g$.

\begin{table}[H]\centering\small
\begin{tabular}{@{}lrrrr@{}}\toprule
Region & By target & By flow & Mean $R_g$ & Median $R_g$ [range]\\\midrule
All fluid & 1.087 & 1.087 & 1.086 & 1.065 [1.030, 1.327]\\
Channel & 1.070 & 1.070 & 1.069 & 1.048 [1.022, 1.291]\\
Cavity & 1.169 & 1.168 & 1.192 & 1.148 [1.060, 1.570]\\\bottomrule
\end{tabular}
\caption{Residual diffusion on 16 repeated flow inputs. 
The target-weighted cavity ratio has a 95\,\% interval of 1.123--1.227. 
Brackets in the final column show observed extrema.}
\end{table}

\panel{83mm}{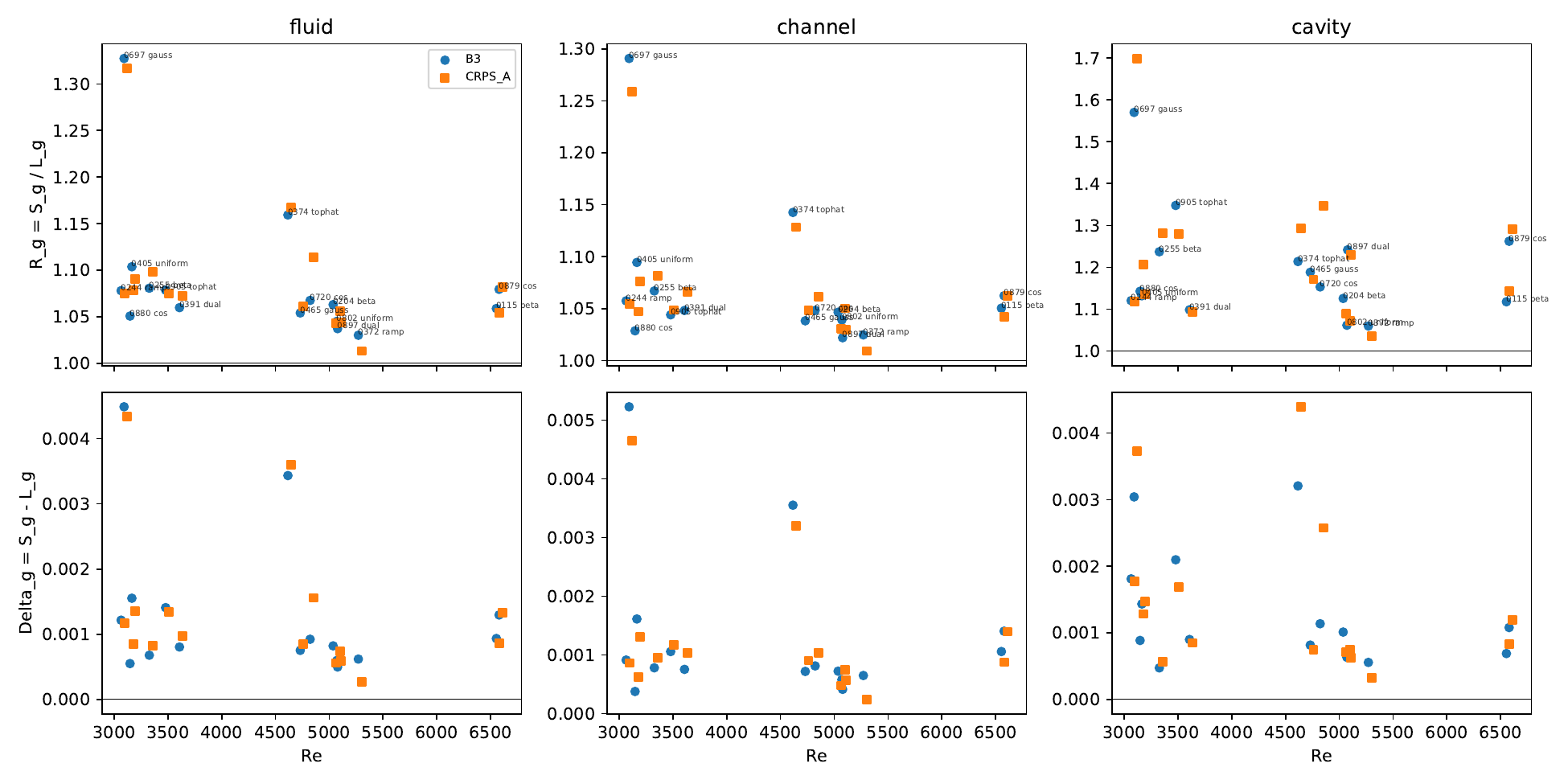}
{Score ratio (top) and absolute excess (bottom) over the reference by inlet and Reynolds number. 
Markers are offset horizontally by $\pm15$ for readability. 
B3 denotes residual diffusion, and CRPS\_A denotes the direct ensemble introduced in Section~\ref{sec:spatial}.
\label{fig:byinput}}

The whole-field result is insensitive to the weighting rule. 
The largest relative gap occurs for a~Gaussian inlet at $\Rey\approx3107$, 
where $R_g$ reaches 1.33 overall and 1.57 in the cavity.
\linebreak
A top-hat profile at $\Rey\approx4631$ gives the largest absolute whole-field excess,
about 0.0034. 
\linebreak
The distinction matters when comparing configurations with different intrinsic variability. 
\linebreak
The 16 inputs provide limited evidence for a trend with Reynolds number alone.

\clearpage

\section{Task B: reconstructing concentration with observed velocity}
\panel{52mm}{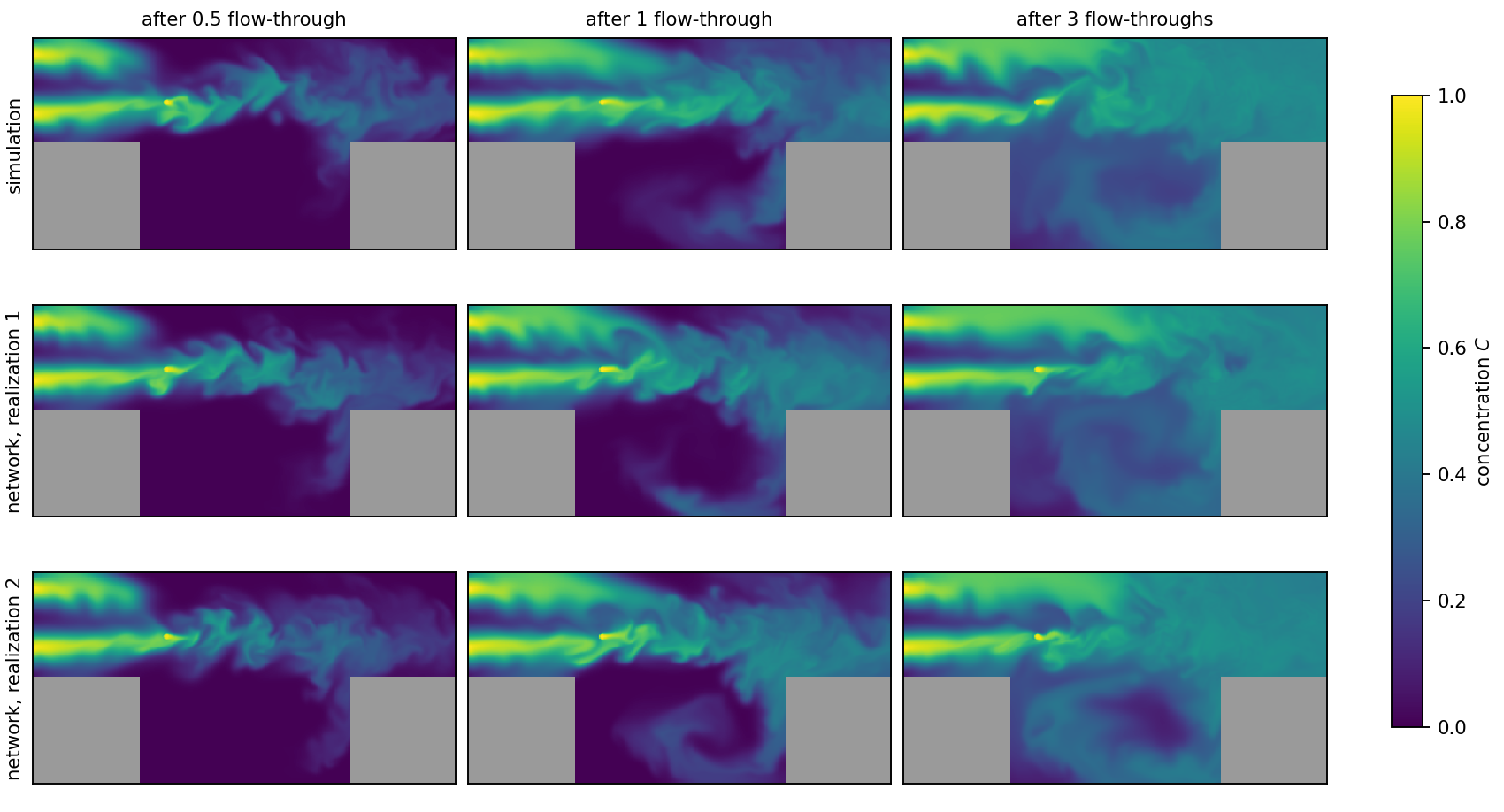}
{Task A at the final snapshot. 
A simulated test field and two synthesized samples share the inlet stripes and the source. 
The shear layer and plume edges differ between realizations.
\label{panel9}}

For cases such as the one in Fig.~\ref{panel9}, 
the scalar fills the channel progressively. 
Across the test set, the~task A score rises from 0.0068 at $K=4$ 
to 0.020 at $K=19$ and 0.023 at $K=59$. 
Over this interval the scalar reaches more of the domain. 
The change in raw score therefore represents both a~changing target and model error. 
At a given time, the predictor knows the prescribed source and profiles, 
but the plume's instantaneous displacement continues to be uncertain.

\panel{56mm}{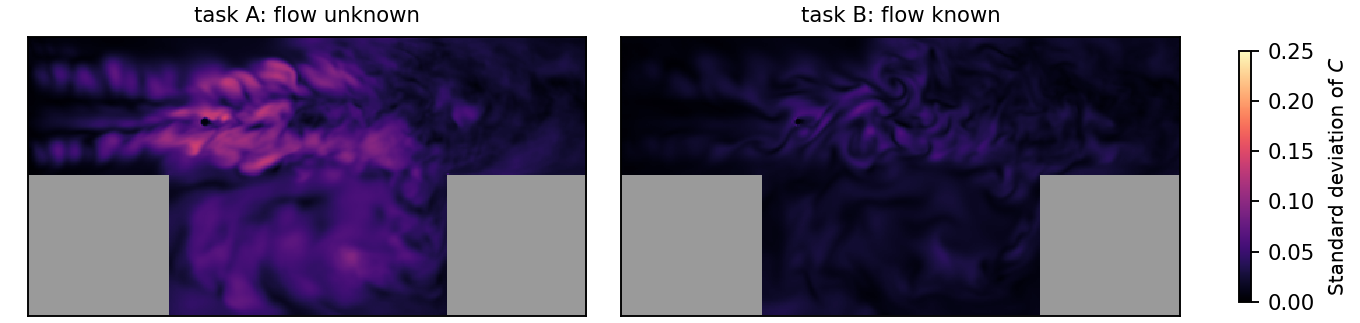}
{Spread across eight concentration samples at the last snapshot.
\\
Observed velocity narrows the uncertainty to bands near plume edges.
\label{panel10}}

\paragraph{Measured velocity.}
Figure~\ref{panel10} illustrates the effect of conditioning on the observed flow. 
\\
Both training and evaluation supply the three velocity components 
at indices $\max(K-h,0)$
\linebreak 
for $h\in\{0,1,3,7\}$. 
At $K=4$, the four indices are therefore $4,3,1,0$. 
The earliest available snapshot supplies the missing history. 
All inputs are at or before the target time.

\paragraph{Generated velocity.}
In task C, the model draws velocity and concentration together. 
To isolate the information carried by measured velocity, 
we also feed generated velocities to the task B model. 
A generated flow can be plausible under the prescribed conditions while its eddies are unrelated to the particular realization being scored. 
We test this distinction on validation cases in Section~\ref{sec:chaining}.

\clearpage
\subsection{How much does observing velocity improve reconstruction?}
\begin{minipage}{.86\linewidth}
We compare the same 200 in-distribution scalar runs at all six scored times (Table~\ref{tab:timeabc}). \\
Task A uses residual diffusion. 
Tasks B and C use the validation-selected multipliers.\\ 
Each entry measures concentration alone, 
including for the joint generator. \\
We define the relative reduction as $100(1-S_B/S_A)$ for mean scores $S_A$ and $S_B$.
\end{minipage}

\begin{table}[H]\centering\small
\begin{tabular}{@{}rrrrr@{}}
\toprule
$K$ & A, prescribed inputs & B, observed flow & C, joint model & Reduction in B\\\midrule
4  & 0.006762 & 0.001639 & 0.007109 & 75.77\,\%\\
9  & 0.013712 & 0.003574 & 0.014083 & 73.94\,\%\\
19 & 0.020325 & 0.005801 & 0.020839 & 71.46\,\%\\
29 & 0.021703 & 0.006519 & 0.022016 & 69.97\,\%\\
39 & 0.022593 & 0.007164 & 0.022930 & 68.29\,\%\\
59 & 0.023114 & 0.007642 & 0.023445 & 66.94\,\%\\\midrule
Pooled & 0.018035 & 0.005390 & 0.018404 & 70.12\,\%\\\bottomrule
\end{tabular}
\caption{Fair CRPS of concentration on \texttt{eval\_test\_id}.\\ The final percentage uses the ratio of pooled scores computed before rounding.}
\label{tab:timeabc}
\end{table}

The relative reduction decreases at each successive evaluation time. 
The absolute difference moves in the opposite direction, from 0.00512 to 0.01547. 
These statements are compatible because the~baseline score increases as the plume spreads. A longer unobserved transport history may contribute to the trend, 
but these comparisons cannot isolate its effect from changes in the concentration field or model errors.

\begin{table}[H]\centering\small
\begin{tabular}{@{}lrrrr@{}}\toprule
Region & A & B & C & Reduction in B versus A\\\midrule
Channel & 0.06003 & 0.01722 & 0.06179 & 71.3\,\%\\
Cavity & 0.03967 & 0.01503 & 0.04034 & 62.1\,\%\\
Near source & 0.08798 & 0.02420 & 0.08833 & 72.5\,\%\\\bottomrule
\end{tabular}
\caption{RMSE of the ensemble mean, pooled over eligible fluid cells, runs and times.\\ The near-source region includes cells less than $r+10$ cells from the center of a source of radius $r$.\\ It overlaps the other regions and excludes source-free runs.}\label{tab:regionsabc}
\end{table}

For the mean field, the relative gain from observing velocity is smallest in the cavity (Table~\ref{tab:regionsabc}). 
Its absolute RMSE in task B is nevertheless smaller than in the channel. 
The regional metric measures errors of the ensemble mean at individual cells. 
A separate diagnostic below examines the uncertainty of the spatial average over the cavity.

\clearpage
\subsection{Regional accuracy and uncertainty in the velocity benefit}
\paragraph{Paired inference.}
For each subset, we draw 10,000 bootstrap samples of its flow groups with replacement. 
Each selected group contributes all its scalar runs and scored times to both models. 
Within a replicate, we divide the sum of cell scores by the number of eligible cells across the selected cases. 
We then form the relative change from the two pooled scores. 
The intervals below use the 2.5th and 97.5th percentiles. 
Near-source comparisons resample groups represented among source-positive runs. 
The intervals describe variation across flows for fixed fitted models. 
We treat regional and time-specific comparisons as exploratory, 
with no adjustment for multiple testing.

\begin{table}[H]\centering\small
\begin{tabular}{@{}lrrrr@{}}\toprule
Region & A & B & C & Reduction in B, \% [95\,\% CI]\\\midrule
All fluid & 0.01803 & 0.00539 & 0.01840 & 70.1 [68.6, 71.5]\\
Channel & 0.02191 & 0.00609 & 0.02236 & 72.2 [70.9, 73.5]\\
Cavity & 0.01040 & 0.00400 & 0.01060 & 61.5 [58.1, 65.2]\\
Near source & 0.03528 & 0.00960 & 0.03596 & 72.8 [70.8, 74.6]\\\bottomrule
\end{tabular}
\caption{Concentration CRPS for 200 in-distribution runs from 86 flow groups.\\ 
Columns B and C use calibrated models. The reduction compares B with A. 
Regions follow Table~\ref{tab:regionsabc}.}
\label{tab:regionalcrps}
\end{table}

The cavity has lower absolute scores than the channel in all three tasks
but benefits less from velocity observations (Table~\ref{tab:regionalcrps}).
At $K=4$, the relative reduction in the cavity is 76.1\,\% [73.1,~79.2].
\\
At $K=59$, it is 58.1\,\% [51.7, 64.1], compared with 70.6\,\% [69.0, 72.1] in the channel.
\\
The region with a smaller score need not benefit more from the added measurements.

\begin{table}[H]\centering\small
\begin{tabular}{@{}lrrr@{}}\toprule
Test set & All fluid & Channel & Cavity\\\midrule
Withheld family & 65.0 [63.5, 66.4] & 65.5 [63.9, 67.0] & 62.9 [59.6, 66.1]\\
Higher $\Rey$ & 67.4 [66.2, 68.7] & 70.1 [68.7, 71.5] & 55.2 [52.5, 58.0]\\\bottomrule
\end{tabular}
\caption{Percentage reduction in concentration CRPS for calibrated B relative to A, 
with paired 95\,\% intervals. 
The withheld family comprises 98 runs in 63 groups and the higher-Re set 100 runs in 61 groups.}
\end{table}

Before calibration, task B already reduces whole-field in-distribution CRPS 
by 69.0\,\% [67.4, 70.5]. 
At higher Reynolds numbers, the uncalibrated cavity reduction is 53.0\,\% [50.2, 56.0].\\ The benefit of observing velocity is present under both choices of residual scale.

\clearpage
\subsection{Can generated velocity replace an observation?}
\label{sec:chaining}
For prescribed inputs $b$ and velocity history $V$, the conditional law satisfies
\[
 P(C\in D\mid b)=\int P(C\in D\mid b,V=v)\,dP(v\mid b)
\]
for any measurable set of concentration fields $D$. 
With exact conditional models and a draw from the appropriate joint history, 
this construction recovers the marginal law. 
\\It provides no information about which particular velocity history occurred in the target simulation.

In a validation control, we generated eight joint samples per case with task C. 
For each member, we retained its velocity at $K$ and formed two histories. 
The frozen variant repeats that velocity at every requested time. 
The independent variant draws each earlier slice separately with task C. 
These two constructions impose different temporal structures of dependence. 
Neither was trained to generate a trajectory. 
We fed each history to task B and compared the resulting concentrations with direct task C samples and with task B supplied with the observed history. 
\\
This control uses unscaled residuals throughout.

\begin{table}[H]\centering\small
\begin{tabular}{@{}lrr@{}}\toprule
Prediction & CRPS [95\,\% CI] & SSR [95\,\% CI]\\\midrule
Direct task C & 0.01810 [0.01668, 0.01956] & 0.80 [0.76, 0.84]\\
B, frozen velocity & 0.01802 [0.01656, 0.01953] & 0.66 [0.62, 0.70]\\
B, independent slices & 0.01817 [0.01670, 0.01968] & 0.62 [0.59, 0.66]\\
B, observed history & 0.00531 [0.00485, 0.00582] & 0.59 [0.57, 0.61]\\\bottomrule
\end{tabular}
\caption{Validation comparison on 100 runs in 62 flow groups. 
SSR denotes the spread--skill ratio of~concentration. 
These cases are separate from the test comparisons in Table~\ref{tab:timeabc}.}\label{tab:chain}
\end{table}

Relative to direct task C, the frozen and independent variants 
change CRPS by $-0.5$\,\% [$-1.7$,~$+0.7$] and $+0.4$\,\% [$-0.8$, $+1.4$], respectively. Both paired intervals include zero. Directly comparing the two generated histories yields a small increase of 0.8\,\% [0.3, 1.4] for independent slices relative to frozen velocity. Each comparison uses its own paired differences and denominator.

Observed velocity reduces CRPS relative to direct generation by 70.6\,\% [69.1, 72.1]. 
Its low SSR in Table~\ref{tab:chain} indicates 
that the spread is still small relative to the remaining mean-field error. 
The two synthetic histories also lower SSR without a clear gain over direct generation. 
This experiment addresses these specific approximations on validation data. 
A generator trained for complete trajectories could behave differently.

\clearpage

\section{Spatial structure at comparable marginal scores}\label{sec:spatial}
\subsection{An invariance and a counterexample}
At two neighboring cells, consider the two equally weighted ensembles
\[
 \mathcal E_1=\{(0,0),(1,1)\},\qquad \mathcal E_2=\{(0,1),(1,0)\}.
\]
Both give probability one half to each value at each cell. 
Their cellwise fair scores coincide for every measured field. 
Yet the mean squared increment between the cells is zero in the first ensemble 
and one in the second. 
More generally, independently permuting member labels at each cell 
leaves every marginal score unchanged. 
We test the practical importance of this invariant property using two trained generators.

\paragraph{Direct ensemble training.}
The alternative U-Net starts from the regression weights.\\ 
It receives pixel noise, noise upsampled from one-eighth of the spatial resolution, 
and a global 16-dimensional random vector. 
It minimizes fair CRPS on four members per input in batches of eight at a learning rate of $10^{-4}$. 
The selected validation checkpoint is at 20,000 updates. \\
Each new field requires a~single forward pass. 
Evaluation uses eight members for both methods.

\begin{table}[H]\centering\small
\begin{tabular}{lcc}\toprule
Diagnostic & Residual diffusion & Direct ensemble\\\midrule
In-distribution CRPS & 0.01803473 & 0.01803342\\
Withheld-family CRPS & 0.02083689 & 0.02100503\\
Higher-Re CRPS & 0.02223058 & 0.02210964\\
Overall spread--skill ratio & 0.77--0.81 & 0.88--0.93\\
High-frequency power ratio & 0.99--1.01 & 1.4--2.8\\
Log-spectral distance & 0.020--0.045 & 0.31--0.45\\
Spread--skill ratio of cavity mean & 0.41--0.58 & 0.14--0.18\\
Time for 473 runs, one L40 & about 5 hours & about 7 minutes\\\bottomrule
\end{tabular}
\caption{Eight-member ensembles. Ranges span the three main test subsets.\\ The power ratio compares predictions with simulations. \\A spread--skill ratio below one indicates insufficient ensemble spread relative to error.}
\end{table}

For the overall spread--skill ratio we use $\sqrt{(M+1)/M}\sqrt{\overline{s^2}}/\mathrm{RMSE}(\bar x)$, where $s^2$ is the cellwise sample variance~\cite{fortin2014}. 
For the cavity statistic, we first average concentration over all cavity fluid cells separately for each member and the target.
We then apply the same formula to these scalar averages across cases. 
This measures uncertainty in bulk filling. 
\\
Local errors of opposite signs may cancel in the spatial average.

The single-pass generator samples about forty times faster on the reported hardware. 
Its overall spread--skill ratio is closer to one, yet it underestimates uncertainty in cavity filling more severely. 
On the in-distribution subset, the cavity-mean 
ratios are 0.412 for diffusion and 0.142 for the direct ensemble. 
The ordering depends on the observable being forecast.

\clearpage
\subsection{Robustness of the score comparison}\label{sec:robust}
\paragraph{Sensitivity to the choice of flow inputs.}
Two distinct leave-one-out calculations address different questions. 
Holding out one realization at a time estimates the attainable score for a fixed input. 
To assess the influence of a full flow configuration on the pooled ratio, 
we also remove that input along with all its scalar runs, realizations, and times.\\ 
We then divide the remaining sum of model scores by the corresponding sum of reference scores.

\begin{table}[H]\centering\small
\begin{tabular}{@{}lr@{}}\toprule
Task A, residual diffusion & Score / estimated floor\\\midrule
All 16 inputs, all fluid cells & 1.0870\\
95\,\% bootstrap interval & 1.0579--1.1238\\
Range over 16 single-input deletions & 1.0733--1.0911\\
All 16 inputs, cavity fluid cells only & 1.1694\\\bottomrule
\end{tabular}
\caption{Sensitivity of the pooled score ratio on accepted realizations.\\ The deletion range describes influence. The bootstrap interval describes resampling uncertainty.}\label{tab:influence}
\end{table}

The deletion range in Table~\ref{tab:influence} shows that the pooled result changes little when any single input is removed. 
The cavity ratio compares cellwise CRPS values with a floor estimated on the same cavity cells. 
Its larger value indicates a larger relative gap to that regional reference. 
\\
This statistic is distinct from the spread--skill ratio of the cavity mean.

\paragraph{Paired comparison on the three main tests.}
We calculate $100(S_{\rm direct}/S_{\rm diffusion}-1)$ on the same runs, with the paired flow-group bootstrap described above. 
Positive values favor diffusion. 
The whole-field estimates and intervals are
\begin{center}\small
\begin{tabular}{@{}lrr@{}}\toprule
Subset & Difference (\%) & 95\,\% interval (\%)\\\midrule
In distribution & $-0.007$ & $[-0.70,\,+0.71]$\\
Withheld family & $+0.807$ & $[-0.23,\,+1.90]$\\
Higher $\Rey$ & $-0.544$ & $[-1.10,\,+0.02]$\\\bottomrule
\end{tabular}
\end{center}
Each whole-field interval includes zero. 
Without a prespecified tolerance, these results cannot demonstrate equivalence. 
The regional comparisons show two local contrasts. 
Near sources in the withheld family, the direct ensemble scores 4.6\,\% higher [1.5, 8.2]. In the higher-Re channel, it scores 0.8\,\% lower [$-1.5$, $-0.2$ for the signed change]. 
\\
These exploratory effects differ in direction and concern different regions.

The flow-deletion analysis above addresses sensitivity of one model's score ratio 
to the repeated inputs. 
The paired comparisons address a different question, 
namely how much the scores of two models differ on the same test flows. 
The analyses share some cases and should not be combined as independent evidence.

\clearpage

\subsection{Where is the variance located?}
The benchmark spectrum uses rows 110--190 in the channel. 
We subtract each row's streamwise mean, apply a Hann window, 
and compute the squared modulus of the real-input Fourier transform along $x$. 
We average these powers over rows and cases, including model forecast members. 
The high-frequency ratio divides summed model power by summed LES power for $k\ge40$,
including wavelengths of ten cells. 
The log-spectral distance is the RMS difference of base-ten log powers over nonzero wavenumbers, with $10^{-30}$ added before taking logs.
The fluctuation analysis in Fig.~\ref{panel11} subtracts the ensemble mean at each position to obtain $q'$. It uses an unwindowed transform along~$x$. We quantify the mean squared increment by
\[
 S_2(\ell)=\avg{[q'(x+\ell,y)-q'(x,y)]^2},
\]
where the average uses eligible pairs and members within each case. We average case statistics before taking model-to-LES ratios. The channel interior uses columns 0--399 and rows 110--190. The cavity interior uses columns 110--290 and rows 10--90.

\panel{63mm}{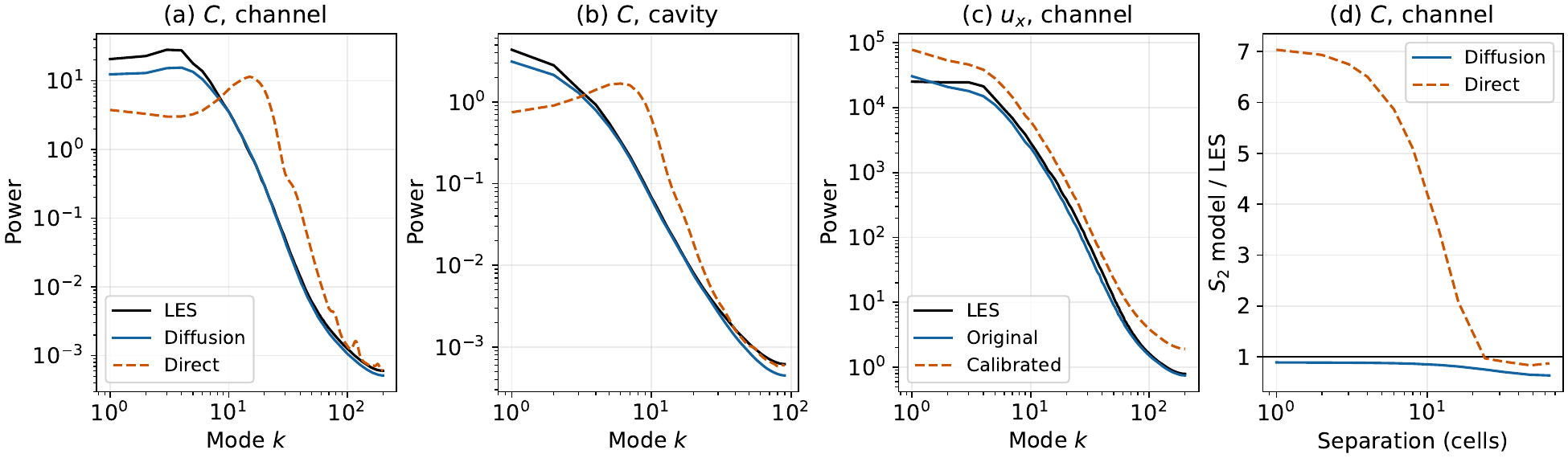}
{Fluctuation power versus streamwise mode index for concentration (channel and cavity) and streamwise velocity (channel), followed by second-order increment ratios for channel concentration. 
\\
All panels use accepted LES realizations. Mode indices refer to the length of each analysis window.
\label{panel11}}

\paragraph{Quality control.}
We recomputed these statistics after excluding seven rejected repeat groups. 
For concentration, we omit a region at a given run and time when the LES fluctuation standard deviation there falls below $10^{-3}$. 
Both generators retain all 660 channel cases and 477 cavity cases. 
Velocity contributes once per flow input and time (96 cases). 
The cavity variance ratio for direct generation changes from 0.91 to 0.93 after filtering, 
while its one-cell second-order increment ratio remains about 5.5.

\paragraph{Short-distance fluctuations.}
The direct model produces excess concentration power at intermediate wavelengths. 
For channel modes 16--63, its summed power is 18.4 times the LES value, 
compared with 0.99 for diffusion. 
At modes 1--3 the corresponding ratios are 0.14 and 0.57. 
\\
The apparent agreement in total variance therefore masks errors of opposite sign at different scales.

\clearpage
\subsection{Higher moments and rare fluctuations}
Two fields with similar variance can have very different local gradients. 
We measure the fourth moment of streamwise increments using $S_4(\ell)=\avg{[q'(x+\ell,y)-q'(x,y)]^4}$. 
It gives more weight to large increments than $S_2$. 
We also estimate a tail frequency from the fraction of fluctuation values with magnitude above four times the LES standard deviation for that case and region. 
\\
We use the same LES scale for the simulation and the forecast.

\begin{table}[H]\centering\small
\begin{tabular}{@{}llrrrr@{}}\toprule
Generator & Interior & Variance & $S_2(1)$ & $S_4(1)$ & Tail frequency\\\midrule
Diffusion & Channel & 0.676 & 0.89 & 0.76 & 0.57\\
Direct & Channel & 0.955 & 7.03 & 20.27 & 1.10\\
Diffusion & Cavity & 0.735 & 1.06 & 1.54 & 0.97\\
Direct & Cavity & 0.927 & 5.50 & 5.14 & 1.26\\\bottomrule
\end{tabular}
\caption{Task A concentration diagnostics divided by their LES counterparts after quality control. 
This~separation is one cell. 
The last column uses the pooled histogram of standardized fluctuations, 
with bin width 0.2. A value of one denotes agreement.}
\label{tab:increments}
\end{table}

In the channel, the absolute frequencies above four LES standard deviations 
are 
0.848\,\% in LES, 
0.482\,\% for diffusion, 
and 0.930\,\% for the direct generator. 
In the cavity, they are 1.062\,\%, 1.032\,\%, and 1.341\,\%, respectively. 
The pooled histograms weight cases by their numbers of field values.

The difference between the last two columns of Table~\ref{tab:increments} is particularly revealing in the channel.
\linebreak
The direct generator exceeds the LES frequency of large concentration fluctuations by about 10\,\%, 
but the fourth moment of adjacent-cell differences is more than twenty times larger.\linebreak 
Large pointwise values and large spatial jumps are distinct events. 
Their contrast supports the spectral evidence of a spatial organization problem.

Residual diffusion is closer to the simulation in both one-cell increment statistics. 
Its channel tail frequency is only 57\,\% of the LES value. 
Within the cavity, its second moment is close to the reference, 
yet its fourth moment is 54\,\% higher. 
Even the model with the closer spectrum 
has differences in the tails of spatial increments.

\paragraph{Finite ensembles.}
The fluctuation diagnostics subtract each ensemble's sample mean 
and average the resulting powers over its members. 
They describe empirical ensembles of eight model draws and four to eight LES realizations. 
Finite ensemble size affects the resulting moments, especially the fourth moment. 
We interpret the ratios as descriptive diagnostics. 
The transport analysis below uses a sample covariance with the degrees-of-freedom correction and a separate comparison at matched sample counts.

For independent, identically distributed draws at a cell, 
the expected mean squared deviation from the sample mean is $(n-1)\sigma^2/n$. 
Even under identical laws this gives a ratio of expected empirical energies 
of $(7/8)/(3/4)=7/6$ for eight versus four draws. 
The same calculation applies to centered increments at second order. 
Fourteen of the 16 inputs have eight accepted realizations, 
so this example describes only the most unequal comparison. 
It gives no universal correction for fourth moments or tail frequencies. 
\\
Those summaries can also be sensitive to individual inputs and to the estimated LES scale.
\clearpage
\subsection{Sensitivity to ensemble size and flow selection}
We repeat the spatial diagnostics with exactly as many model members 
as accepted LES realizations. 
We enumerate all 70 four-member and 56 five-member subsets for the two affected inputs. 
Each subset has its own cellwise mean. 
We average the resulting diagnostics within each case before pooling cases, 
so the number of subsets gives no extra weight to an input. 
For exceedances, we pool subset-averaged counts and denominators. 
For the other 14 inputs, all eight members remain available.

\begin{table}[H]\centering\small
\begin{tabular}{@{}llrr@{}}\toprule
Region & Statistic & Diffusion & Direct ensemble\\\midrule
Channel & Variance & 0.68 [0.63, 0.72] & 0.96 [0.88, 1.05]\\
 & $S_2(1)$ & 0.89 [0.87, 0.92] & 7.0 [5.6, 9.0]\\
 & $S_4(1)$ & 0.76 [0.64, 0.82] & 20.3 [12.5, 40.9]\\
 & Modes 16--63 & 0.99 [0.94, 1.08] & 18.4 [12.7, 29.4]\\\midrule
Cavity & Variance & 0.73 [0.67, 0.81] & 0.93 [0.84, 1.04]\\
 & $S_2(1)$ & 1.06 [0.98, 1.21] & 5.5 [4.3, 7.4]\\
 & $S_4(1)$ & 1.54 [1.22, 2.11] & 5.1 [3.5, 8.7]\\
 & Modes 16--63 & 0.91 [0.83, 1.01] & 1.94 [1.72, 2.26]\\\bottomrule
\end{tabular}
\caption{Concentration diagnostics relative to LES with eight model members. 
Bands sum the unwindowed fluctuation powers. 
Each of 10,000 paired bootstrap replicates resamples 16 entire flow inputs and recomputes the pooled ratio. Brackets give percentile 95\,\% intervals.}
\label{tab:uncert}
\end{table}

Matching changes the direct ensemble's channel $S_4(1)$ ratio 
from 20.3 to 19.9 and its cavity ratio from 5.1 to 4.9. 
The corresponding diffusion ratios change from 0.76 to 0.76 and from 1.54 to 1.51. 
The large excess of short-distance variation persists. Its precise magnitude depends on which inputs are included. 
Deleting one input at a time gives channel $S_4(1)$ ratios of 18.9--32.3 
for the direct ensemble.

Table~\ref{tab:uncert} illustrates a trade-off. 
The direct ensemble comes closer to the total channel variance, yet places far too much energy in modes 16--63. 
Diffusion reproduces the energy in that band while still underestimating total variance. 
Matching the number of draws need not have equally small effects on every diagnostic. 
For example, the original task C generator's channel $u_x$ exceedance ratio 
at four LES standard deviations falls from 0.65 to 0.57.

\clearpage
\subsection{Scoring spatial increments directly}
On the 16 repeated inputs, the target-weighted whole-field CRPS ratios 
to the conditional reference are 1.087 for diffusion and 1.091 for the direct ensemble. 
The paired change relative to diffusion is $+0.38$\,\% [$-0.32$, 1.14], or $+0.25$\,\% [$-0.43$, 1.03] with equal flow weights. 
\\
These intervals include zero and do not demonstrate equivalence.

We use the variogram score of Scheuerer and Hamill~\cite{scheuerer2015} 
with a correction for finite ensemble size. 
For two cells $a,b$ separated by $r$ in one coordinate, 
define $d_m=|C_m(a)-C_m(b)|^p$ for model member $m$ 
and $t=|C_{\rm LES}(a)-C_{\rm LES}(b)|^p$ for one target. 
We use raw fields and retain the pairing within each draw. 
With $\bar d$ and $s_d^2$ the sample mean and unbiased variance of the $M=8$ increments after transformation, the corrected variogram score per pair is
\[
 V=(t-\bar d)^2-s_d^2/M .
\]
For independent members independent of the target given the inputs, 
the correction removes the contribution of sampling variance in $\bar d$. Lower scores indicate closer agreement. We average over valid pairs in the interior rectangles without wrapping, then over realization--snapshot targets, including all 660 run--time cases. The final score gives identical weight to $r=1,2,3,4,6,8,12,16,24,32,48,64$ cells.

\panel{72mm}{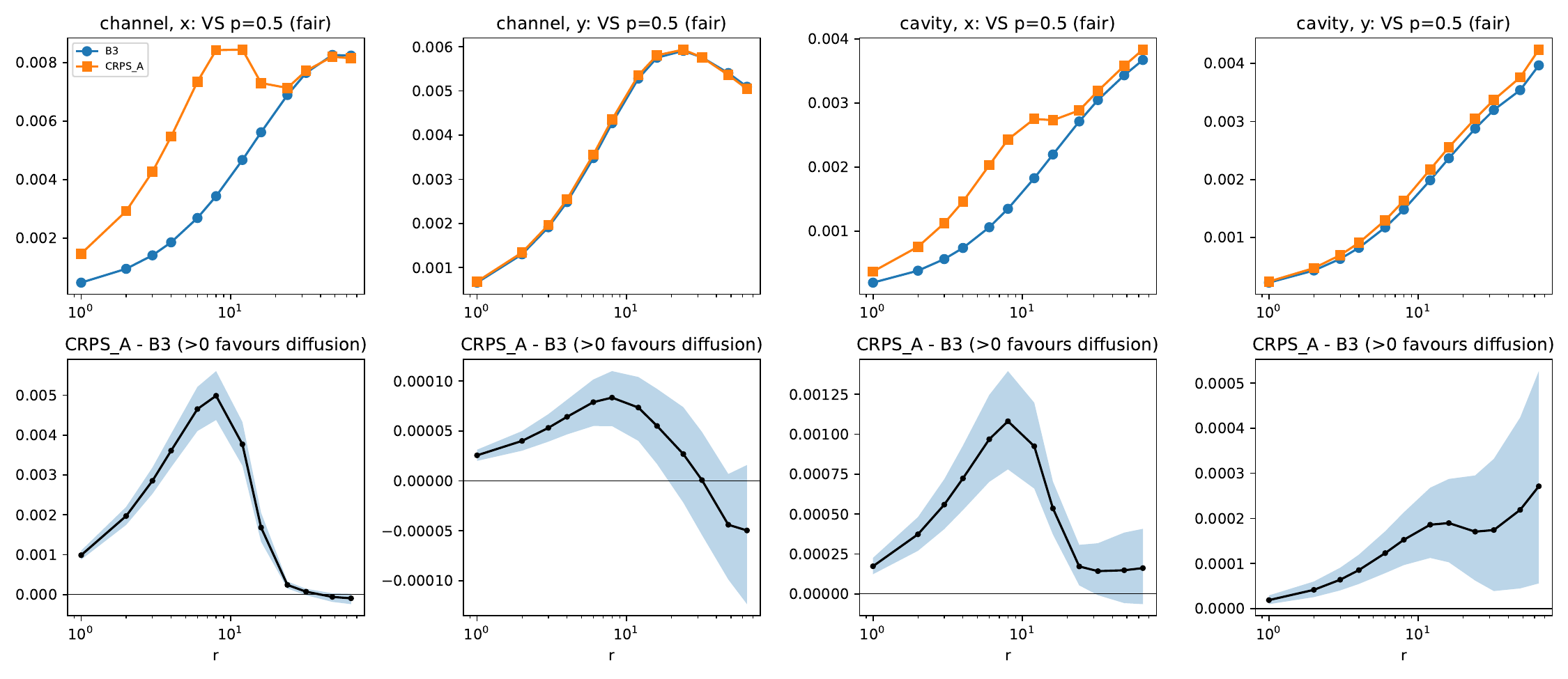}
{Corrected scores for $p=0.5$ by direction and separation in cells (top) 
and direct minus diffusion scores (bottom). 
Positive differences favor diffusion. B3 and CRPS\_A denote diffusion and the direct ensemble.
\label{fig:vs}}

\begin{table}[H]\centering\small
\begin{tabular}{@{}lrrr@{}}\toprule
Interior & Cellwise CRPS & Variogram along $x$ & Variogram along $y$\\\midrule
Channel & $-0.19$ [$-0.92$, 0.49] & 47.3 [38.9, 57.6] & 0.9 [0.2, 1.6]\\
Cavity & 2.71 [$-0.38$, 5.62] & 28.1 [23.5, 32.8] & 7.5 [4.2, 10.4]\\\bottomrule
\end{tabular}
\caption{Percentage change $100(S_{\rm direct}/S_{\rm diffusion}-1)$ for each score on identical rectangles and 4,968 targets, with paired 95\,\% intervals over flows. Positive values favor diffusion. Variogram scores use $p=0.5$.}\label{tab:pairedvs}
\end{table}
In both rectangles, the CRPS interval includes zero, while the streamwise variogram score clearly favors diffusion (Table~\ref{tab:pairedvs}). At one cell, the streamwise increases reach 205\,\% and 87\,\% in the channel and cavity. At 64 cells, both intervals include zero. The ordering averaged over distances persists for $p=1$, without the correction and after the fluctuation filter.

\clearpage

\section{Task C: joint fields and resolved scalar transport}
\subsection{Calibration and fluctuation energy in Task C}
The joint generator scales residuals separately for each component. 
Validation selects multipliers through minimizing the corresponding fair CRPS. 
Table~\ref{tab:calibration} compares the original 
and calibrated forecasts on the in-distribution test. 
All four components improve in aggregate CRPS, 
and their spread--skill ratios move closer to one.

\begin{table}[H]\centering\small
\begin{tabular}{@{}lrrrrr@{}}\toprule
 & & \multicolumn{2}{c}{Fair CRPS} & \multicolumn{2}{c}{Spread--skill ratio}\\
\cmidrule(lr){3-4}\cmidrule(l){5-6}
Field & $\gamma$ & Before & After & Before & After\\\midrule
$C$   & 1.15 & 0.018563 & 0.018404 & 0.774 & 0.880\\
$u_x$ & 1.60 & 1.262919 & 1.212581 & 0.643 & 0.988\\
$u_y$ & 1.60 & 0.771520 & 0.743565 & 0.630 & 0.969\\
$u_z$ & 1.10 & 0.478912 & 0.477787 & 0.887 & 0.967\\\bottomrule
\end{tabular}
\caption{Task C on \texttt{eval\_test\_id}. 
Concentration is dimensionless. Velocity CRPS uses the original solver output $300u_i$ with $u_i$ in lattice units. 
The released fields and the flux analysis use $u_i/U_b$. 
\\
Compare scores within each row.}
\label{tab:calibration}
\end{table}

\begin{table}[H]\centering\small
\begin{tabular}{@{}lrrrr@{}}\toprule
&\multicolumn{2}{c}{Channel interior}&\multicolumn{2}{c}{Cavity interior}\\
\cmidrule(lr){2-3}\cmidrule(l){4-5}
Field & Before & After & Before & After\\\midrule
$C$ & 0.671 & 0.886 & 0.744 & 0.980\\
$u_x$ & 0.851 & 2.178 & 1.233 & 3.158\\
$u_y$ & 0.775 & 1.985 & 0.945 & 2.418\\
$u_z$ & 0.685 & 0.829 & 0.847 & 1.025\\\bottomrule
\end{tabular}
\caption{Model-to-LES fluctuation variance ratios in the quality-controlled repeated-input experiment. 
Velocity is counted once per flow input and snapshot (96 cases), 
using the first available scalar run in each group. 
Concentration uses the retained scalar cases described above.}
\label{tab:energy}
\end{table}

For a fixed predicted mean, 
multiplying velocity residuals by $\gamma$ 
multiplies the variance about their ensemble mean by $\gamma^2$. 
The streamwise cavity ratio in Table~\ref{tab:energy} 
therefore rises from 1.233 to approximately $1.233\times1.6^2\approx3.16$. 
Concentration undergoes additional clipping to $[0,1]$, 
so the same scaling identity need not hold exactly.

After calibration, the cavity $u_x$ 
fourth moment of one-cell increments reaches 4.24 times the LES value. 
The frequency of fluctuations above four LES standard deviations in magnitude 
reaches 19.8 times the reference frequency. 
The absolute frequencies in the cavity are 
0.327\,\% in LES, 
1.136\,\% before calibration, 
and 6.494\,\% after calibration. 
In the channel, the corresponding frequencies are 
0.293\,\%, 0.192\,\%, and 2.330\,\%. 
Because the threshold uses a common LES scale, 
increasing the model variance alone can raise this frequency 
even if the shape of the standardized model distribution is unchanged.

For cavity $u_x$, the paired 95\,\% intervals for the calibrated variance, 
$S_4(1)$ and exceedance ratios are 
[2.57, 4.15], [3.75, 4.71] and [14.9, 26.2], 
respectively. \\
For cavity concentration, 
the variance ratio of 0.980 coexists with an $S_4(1)$ ratio of 1.63 [1.27, 2.49] and an exceedance ratio of 1.50 [1.30, 1.70]. The velocity spread--skill ratio and the fluctuation diagnostics use different populations and denominators.
\\
A spread that corresponds to the prediction error can exceed the variability of repeated simulations.

\clearpage
\subsection{Resolved flux from paired fields}
The joint generator supplies a direct test of the relationship between velocity and concentration.
We~retain the pairing of fields within each draw. 
For every scalar input, time and cell, 
write $v_i=u_i/U_b$ and calculate the sample covariance across realizations,
\[
 f_i=\frac{1}{n-1}\sum_{m=1}^n(v_{i,m}-\bar v_i)(C_m-\bar C),
 \qquad F_i=\avg{f_i}.
\]
The bar denotes a local ensemble mean. 
We use all eight model samples and the four, five, or eight accepted LES realizations available for the corresponding input. 
The outer average gives an equal weighting to eligible cell--run--snapshot combinations across 110 scalar runs and six times. 
We estimate each input's covariance before pooling, so a change in the mean across inlet profiles does not enter the fluctuation flux.

The channel and cavity use their full fluid masks. 
At the mouth we average over columns 101--299 and rows 100--101, straddling the opening. 
Since $y$ increases upwards, a negative $F_y$ indicates a~downward contribution to resolved scalar transport. 
The two-row average is a mid-plane diagnostic. 
It excludes transport by the mean flow, molecular diffusion, and unresolved subgrid flux, and cannot measure the net three-dimensional mass exchange.

\begin{table}[H]\centering\small
\begin{tabular}{@{}llrrr@{}}\toprule
Region & Component & LES $\times10^3$ & Original / LES & Calibrated / LES\\\midrule
Mouth & $F_y$ & $-2.482$ & 0.56 [0.46, 0.65] & 1.02 [0.84, 1.19]\\
Mouth & $F_x$ & $+2.41$ & 0.56 [0.47, 0.65] & 1.04 [0.87, 1.19]\\
Channel & $F_y$ & $-0.639$ & 0.58 [0.51, 0.66] & 1.07 [0.93, 1.22]\\
Cavity & $F_y$ & $-0.362$ & 0.54 [0.42, 0.73] & 1.00 [0.77, 1.34]\\\bottomrule
\end{tabular}
\caption{Resolved fluxes in task C. 
Only the LES column is scaled by $10^3$. 
For each of 10,000 paired resamples of the 16 flow inputs, 
we pool the model and LES covariances separately and take their ratio. 
Brackets give 95\,\% percentile intervals.}
\label{tab:flux}
\end{table}

Before calibration, 
the model recovers the direction of the vertical flux 
but only about 54--58\,\% of its magnitude across the three regions. 
\\
The calibrated point estimates approach one in all three regions (Table~\ref{tab:flux}). 
\\
At the mouth, the LES spanwise flux is just $-2.27\times10^{-5}$, 
compared with $-2.48\times10^{-3}$ vertically. 
\\
A ratio with a denominator this close to zero is unstable, 
so we focus on the in-plane components.

\clearpage
\subsection{A near-correct flux can conceal weak coupling}
Let $s_v$ and $s_C$ be the square roots of the pooled local sample variances of vertical velocity and concentration. 
Define the pooled correlation $r=F_y/(s_vs_C)$. With subscripts M and L for model and LES, the following identity separates correlation and amplitude contributions.
\[
 \frac{F_{y,\mathrm M}}{F_{y,\mathrm L}}
 =\frac{r_{\mathrm M}}{r_{\mathrm L}}\,
  \frac{s_{v,\mathrm M}}{s_{v,\mathrm L}}\,
  \frac{s_{C,\mathrm M}}{s_{C,\mathrm L}} .
\]
\begin{table}[H]\centering\small
\begin{tabular}{@{}lrrrrr@{}}\toprule
 & $10^3 F_y$ & $r$ & $s_v/s_{v,\mathrm L}$ & $s_C/s_{C,\mathrm L}$ & $F_y/F_{y,\mathrm L}$\\\midrule
LES & $-2.482$ & $-0.372$ & 1.000 & 1.000 & 1.000\\
Task C & $-1.382$ & $-0.285$ & 0.947 & 0.767 & 0.557\\
Calibrated C & $-2.537$ & $-0.285$ & 1.515 & 0.882 & 1.022\\\bottomrule
\end{tabular}
\caption{Decomposition of the vertical flux at the cavity mouth, 
pooled over all six scored times. 
\\
Values are rounded independently.}
\label{tab:decomp}
\end{table}

The uncalibrated model combines a weaker correlation magnitude with insufficient variability in concentration. 
After calibration, the correlation magnitude remains about 77\,\% of the LES value. 
\linebreak
The root-mean-square vertical velocity fluctuation rises to 1.515 times the LES value, 
corresponding to about 2.29 times the variance. 
This excess compensates for weaker coupling 
and the remaining concentration deficit (Table~\ref{tab:decomp}). 
Positive multiplicative rescaling alone preserves correlation. 
Clipping of concentration can alter it slightly.

\panel{63mm}{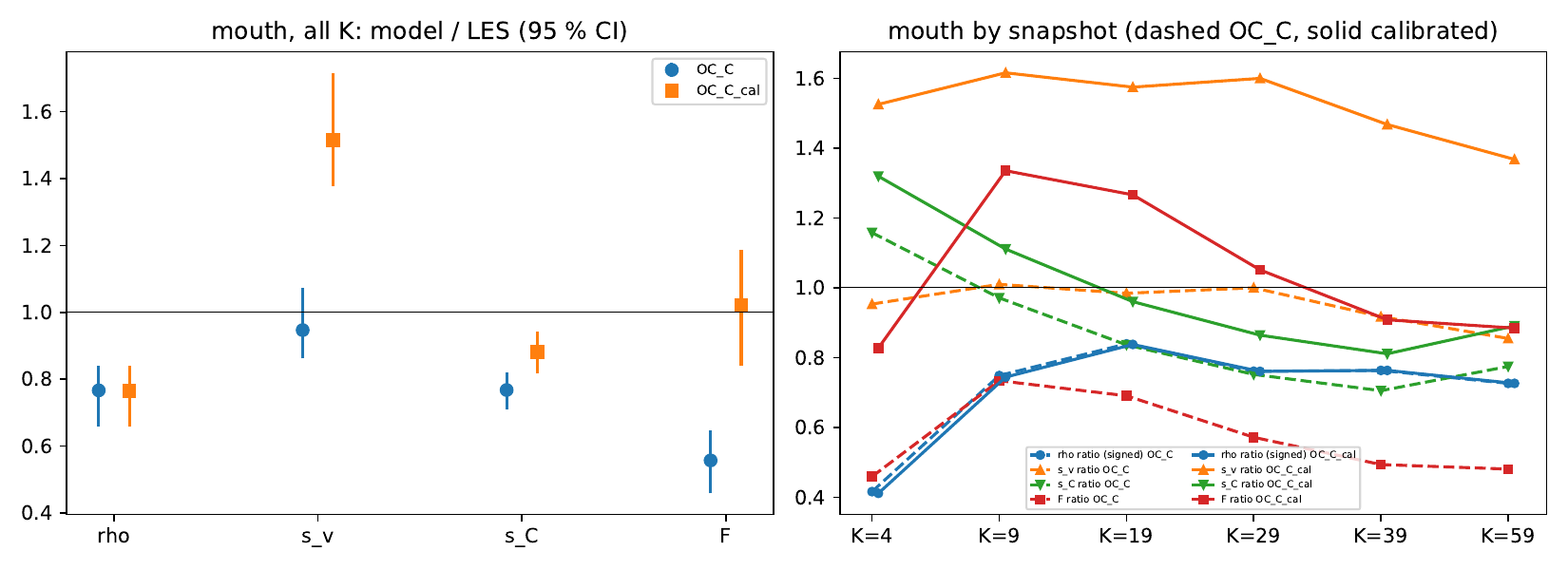}
{Factors in the mouth flux ratio, pooled over time with paired 95\,\% intervals (left)
\\ and by snapshot (right). 
OC\_C and OC\_C\_cal denote original and calibrated joint generation. 
\\
The correlation ratio uses signed correlations.
\label{fig:decomp}}

The calibrated correlation ratio is 0.765 [0.657, 0.840]. 
The corresponding velocity and concentration amplitude ratios are 1.515 [1.378, 1.717] and 0.882 [0.817, 0.943]. 
The signed difference in correlation from LES is $+0.087$ [0.055, 0.135], denoting a weaker negative association. 
\\
Each factor has a paired interval excluding one, while the interval for their product includes one. 
\\
We recompute each factor from pooled moments within each resample.

\clearpage
\subsection{Separating velocity scaling from concentration scaling}
Within a case, the predicted mean is fixed across draws. 
Before clipping, centering the calibrated samples multiplies each fluctuation by its component multiplier. 
For identical draws and weights,
\[
 F_y^{\rm scaled}=\gamma_{u_y}\gamma_C F_y^{\rm original}.
\]
We reconstructed all four combinations from the stored means 
and residuals using the same model members. 
After reversing the training transformations, 
we evaluated the covariance both before and after restricting concentration to $[0,1]$. 
The unclipped samples satisfy the scaling identity to within $10^{-10}$ in normalized flux. 
Marginal CRPS selected the factors independently of this flux.

\begin{table}[H]\centering\small
\begin{tabular}{@{}lrrrr@{}}\toprule
Scaling & $\gamma_{u_y}$ & $\gamma_C$ & Before clipping & After clipping [95\,\% CI]\\\midrule
None & 1 & 1 & 0.5568 & 0.557 [0.458, 0.647]\\
Concentration only & 1 & 1.15 & 0.6403 & 0.639 [0.526, 0.742]\\
Vertical velocity only & 1.60 & 1 & 0.8909 & 0.891 [0.733, 1.035]\\
Both & 1.60 & 1.15 & 1.0245 & 1.022 [0.841, 1.188]\\\bottomrule
\end{tabular}
\caption{Measured ratios of model to LES vertical flux at the mouth, 
pooled over six snapshots. 
\\
Both columns use the same LES denominator. 
Intervals resample the 16 flow inputs.}\label{tab:scale}
\end{table}

Velocity scaling alone raises the ratio from 0.557 to 0.891, 
whereas concentration scaling alone raises it to 0.639. 
Applying the product of multipliers to the original clipped ratio before rounding predicts $0.556592\times1.60\times1.15=1.0241$. 
The observed 1.0222 is close to this prediction. 
\\
The gain largely follows from changes in amplitude.

\paragraph{Physical bounds and covariance.}
Across fluid cells, 13.7\,\% of original concentration samples fall below zero 
before clipping, and 0.15\,\% exceed one. 
With $\gamma_C=1.15$, these fractions rise to 15.2\,\% and 0.20\,\%. 
Yet clipping reduces the magnitude of the mouth flux by only 0.04--0.23\,\% 
across the~four settings---the frequency of violations throughout the domain 
and their effect on a~covariance at the opening measure different properties. 
The small change in flux does not establish that the~generated field respects concentration bounds before postprocessing.

\clearpage
\subsection{Local dependence and variation across the opening}
\paragraph{Local correlations as a separate check.}
A ratio of pooled moments gives more influence to regions of large fluctuations 
than an arithmetic mean of local correlations. 
We therefore also compute correlations at each cell, 
run, and time where both LES standard deviations exceed $10^{-3}$ in normalized units. 
We use the first $n_{\rm LES}$ model draws 
and exclude cases with zero model variance in either variable. 
At the mouth, the mean local correlation is $-0.458$ for LES 
and $-0.321$ for both model variants to three decimal places. 
Matching the number of draws reduces one source of incomparability, 
although local estimates remain noisy with so few realizations.

The two correlation summaries differ in magnitude but lead to the same interpretation. 
Agreement in the pooled flux after calibration gives little evidence 
that the generator has learned the strength of the local velocity--concentration dependence.

\panel{61mm}{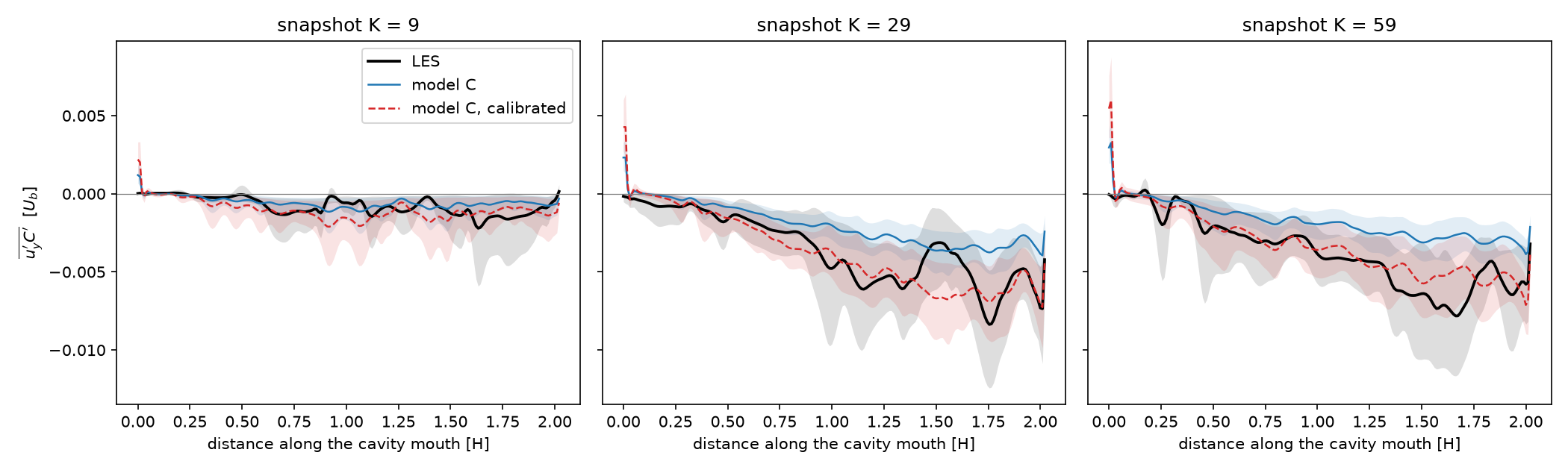}
{Resolved vertical scalar flux at the cavity mouth for three snapshots. 
Each profile averages the two rows at the opening and all 110 scalar runs. 
Shading shows pointwise 95\,\% intervals from resampling the 16 flow inputs. 
Distance is measured from the upstream edge in units of channel height. 
Negative values indicate downward transport.
\label{fig:mouth}}

Figure~\ref{fig:mouth} resolves the flux along the opening. 
The pointwise bands describe each profile separately. 
To locate model errors, we estimate the difference directly, 
retaining the pairing by flow input. 
This also allows us to account for examining many positions and times (Section~\ref{sec:pairedflux}).

\begin{table}[H]\centering\small
\begin{tabular}{@{}rrrr@{}}\toprule
$K$ & LES $10^3F_y$ & Original / LES & Calibrated / LES\\\midrule
4 & $-0.135$ & 0.46 [0.17, 1.99] & 0.83 [0.29, 3.48]\\
9 & $-0.763$ & 0.73 [0.64, 1.13] & 1.34 [1.16, 2.04]\\
19 & $-2.71$ & 0.69 [0.49, 0.95] & 1.27 [0.90, 1.73]\\
29 & $-3.51$ & 0.57 [0.48, 0.69] & 1.05 [0.88, 1.27]\\
39 & $-4.09$ & 0.49 [0.37, 0.64] & 0.91 [0.68, 1.17]\\
59 & $-3.68$ & 0.48 [0.38, 0.59] & 0.88 [0.70, 1.09]\\\bottomrule
\end{tabular}
\caption{Vertical flux ratios by snapshot at the mouth, 
with paired 95\,\% intervals across flow inputs. 
These intervals are pointwise in time.}
\label{tab:mouthtime}
\end{table}

The early ratio at $K=4$ is poorly constrained because the reference flux is small. 
From $K=9$ to 59, the calibrated point estimate falls from 1.34 to 0.88 
(Table~\ref{tab:mouthtime}). 
The pooled ratio of 1.02 divides the fluxes averaged over time. 
Larger absolute fluxes at later times therefore carry greater weight in that ratio. 
A near-unit pooled value can exist alongside errors in both timing and spatial distribution.

Errors in the positive and negative contributions can cancel 
when the signed flux is averaged over the opening. 
We examine this possibility by separating the contributions before averaging.

\clearpage

\subsection{Opposing contributions at the cavity mouth}
At each cell, scalar run, and time, we split the estimated covariance $f_y$ by sign. 
Using the same denominator in both averages, we define
\[
 F^+=\avg{\max(f_y,0)},\qquad F^-=\avg{\min(f_y,0)},\qquad
 I=1-\frac{|F_y|}{\avg{|f_y|}} .
\]
Thus $F_y=F^++F^-$ and $\avg{|f_y|}=F^+-F^-$. 
The index $I$ measures the fraction of mean absolute covariance lost through cancellation. 
This partitions local fluctuation fluxes by sign, 
independently of the direction of instantaneous fluid motion.

\panel{57mm}{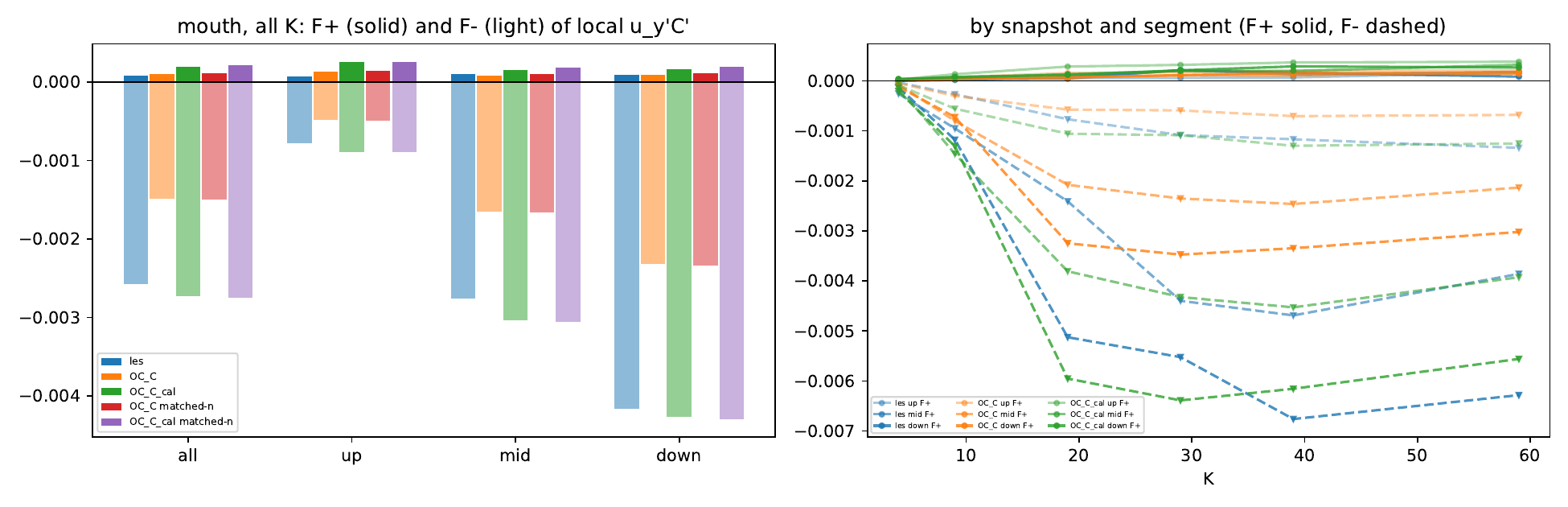}
{Positive and negative contributions by segment, pooled (left) and by time (right). 
Upstream, middle and downstream segments span columns 101--166, 167--233 and 234--299. 
Matched ensembles use the~local LES sample count. 
OC\_C is the original generator and OC\_C\_cal its calibrated version.
\label{fig:signed}}

Over the whole opening, 
contributions of opposite sign cancel about 13\,\% 
of the mean absolute local flux in both model variants and 7\,\% in LES. 
The calibrated index is 0.131 [0.094, 0.172] 
compared with 0.065 [0.025, 0.101] in LES. 
The contrast is largest upstream, where the indices are about 0.44 and 0.16. 
Repeating the sign split within model subsets matched to the LES sample count 
increases the pooled positive contribution by about 10\,\% 
and leaves the upstream excess apparent.

Both model variants place a positive flux in the first cells at the upstream edge, 
where the LES flux is close to zero. 
Over the upstream third, 
$F^+$ is $2.52\times10^{-4}$ for the calibrated model 
and $0.67\times10^{-4}$ for LES. 
The paired difference is $1.85$ [1.20, 2.61] in units of $10^{-4}$. 
\\
The positive excess remains despite the small error 
in the signed average over the entire opening.

\clearpage

\subsection{Where does the flux profile differ from LES?}\label{sec:pairedflux}
Let $H_K(x)$ average the two mouth rows and all 110 scalar runs at snapshot $K$.\\ 
Write $D_K(x)=H_{{\rm M},K}(x)-H_{{\rm L},K}(x)$. 
Positive differences indicate a change towards upward transport. 
We estimate the difference again in each of 10,000 paired flow-group bootstrap samples.\\ 
Let $s_K(x)$ denote the standard deviation of these estimates. 
For a set $\mathcal I$ of positions and times, 
we use the~approximate simultaneous 95\,\% band $D_K(x)\pm q s_K(x)$, 
where $q$ is the 95th percentile over replicates $b$ of
\[
 \max_{(K,x)\in\mathcal I}
 \frac{|D_K^{(b)}(x)-D_K(x)|}{s_K(x)} .
\]
We take the maximum separately for each model, 
first over 199 positions per snapshot 
and then over all $6\times199$ positions and times. 
For the calibrated model, $q$ ranges from 3.05 to 3.22 per snapshot 
and reaches 3.57 jointly. 
The profile averaged over time has its own 199-position band.

\panel{69mm}{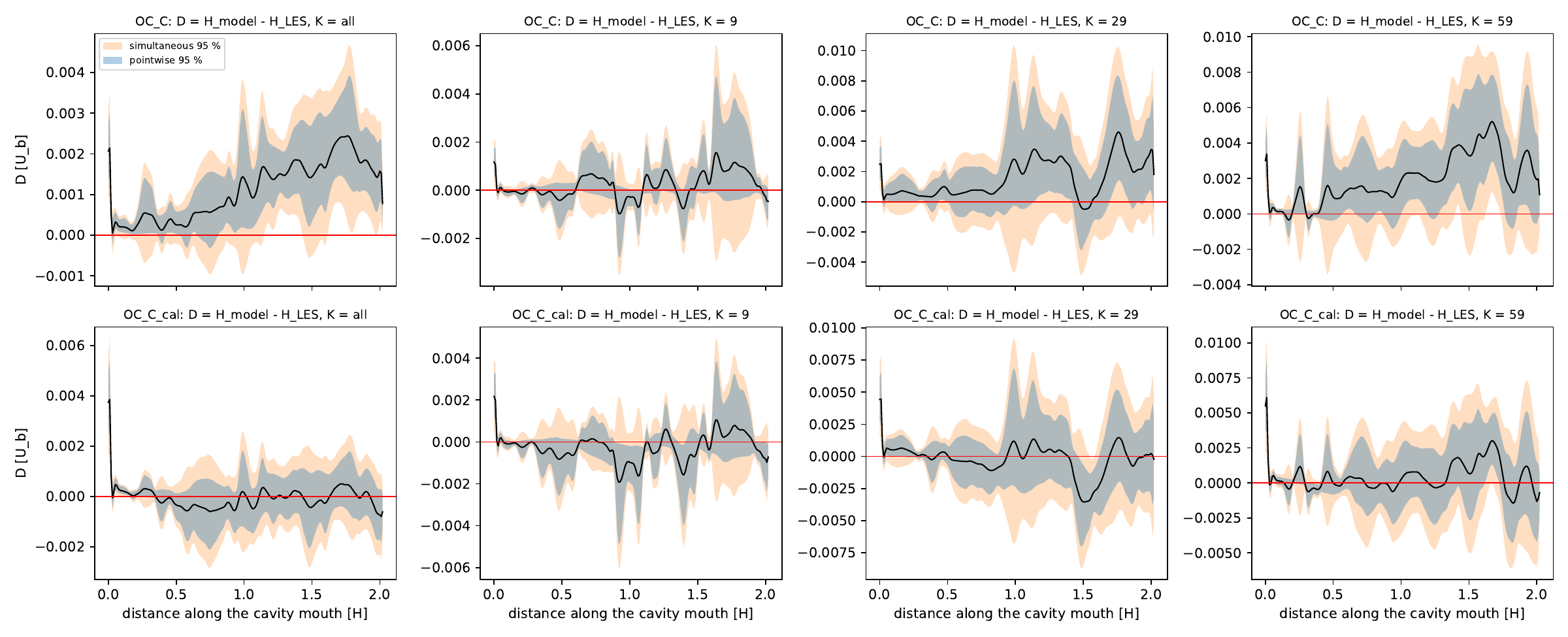}
{Model minus LES flux, original (top) and calibrated (bottom). 
Blue shading shows pointwise 95\,\% intervals. 
Orange shading shows simultaneous 95\,\% bands for each curve separately. 
\\
The text evaluates the wider joint band over six snapshots.
\label{fig:pairedflux}}

\paragraph{Upstream edge.}
Column $x$ lies $(x-101)/98$ channel heights from the upstream edge of the opening. 
For the calibrated model, the joint band excludes zero only near the upstream edge.
\linebreak 
The difference is positive 
at $x=101$ for $K=9$, 
at $x=101$--$102$ for $K=19,29,39,59$, 
and also at $x=106$ for $K=19$. 
No position passes this criterion at $K=4$. 
For the time-averaged calibrated profile, 
the band excludes zero at $x=101$--$102$ and $106$--$109$, 
that is, within 0.08 channel heights of the edge. 
Before calibration, the pooled profile also underestimates 
downward flux over $x=214$--$241$ and $260$--$298$ (1.15--1.43 and 1.62--2.01 channel heights).

\paragraph{Region of strong downward transport.}
At $K=29$, the calibrated model transports more scalar downwards 
over $x=253$--$256$, 1.55--1.58 channel heights from the edge (mean $D=-0.00302$). 
At $K=59$, it transports less over $x=264$--$265$, at 1.66--1.67 channel heights 
(mean $D=+0.00300$). 
Both departures remain significant after adjustment across the 199 positions 
within their respective snapshots. 
Neither survives joint adjustment over all six times. 
\\These are differences in flux at fixed positions, 
distinct from a displacement of the minimum.

\clearpage

\subsection{Average profiles and local discrepancies}
For the pooled profile $H(x),$ we average $H_K(x)$ over the six times. 
We compare
\[
 E_{\rm profile}=\frac{\sum_x|H_{\rm M}(x)-H_{\rm L}(x)|}{\sum_x|H_{\rm L}(x)|},
 \qquad
 E_{\rm local}=\frac{\sum|f_{y,\rm M}-f_{y,\rm L}|}{\sum|f_{y,\rm L}|}.
\]
The second sum retains both rows, individual runs and times. 
Taking absolute differences before averaging retains errors 
that can cancel in the profile. The denominators also differ.

\begin{table}[H]\centering\small
\begin{tabular}{@{}lrrr@{}}\toprule
Metric & Original & Calibrated & Change [95\,\% interval]\\\midrule
$E_{\rm profile}$ & 0.443 & 0.125 & $-0.318$ [$-0.372$, $-0.066$]\\
$10^3$ profile RMSE & 1.305 & 0.504 & $-0.801$ [$-1.105$, $-0.172$]\\
$E_{\rm local}$ & 0.833 & 1.022 & $+0.189$ [0.105, 0.272]\\\bottomrule
\end{tabular}
\caption{Mouth flux discrepancies pooled over six times. 
Changes are calibrated minus original, paired by flow input. 
Resampling adds variability to estimated profiles 
and can shift bootstrap distributions of error norms upwards. 
The percentile intervals are approximate.}
\label{tab:localerror}
\end{table}

Calibration reduces the error of the pooled profile 
while increasing the measured local discrepancy. 
The spatial Pearson correlation with the LES profile changes little 
(0.94815 to 0.94791). 
An increase in the empirical local error may reflect sensitivity 
to noisy covariance estimates and differences in the underlying fields.

\paragraph{Interpreting the two errors.}
The calibrated profile can improve even when the empirical local error increases. 
Calibration multiplies the covariance before clipping by 1.84, heightening its sampling fluctuations along with its signal. 
Averaging over runs and times before taking absolute differences can suppress some of these fluctuations. 
We assess this sensitivity by varying the number of model and LES members separately.

\paragraph{Position of the minimum.}
The pooled minimum lies at column 298 for the calibrated model and 274 for LES, 
corresponding to channel heights of 2.01 and 1.77 from the upstream edge. 
The paired shift of 24 cells has a 95\,\% interval of $[-20,33]$. 
At $K=29$ and 59, the calibrated minima lie at columns 298 and 297, 
compared with 273 and 264 in LES. 
These model minima fall in the last cells of the opening, 
next to the downstream cavity corner, where an edge effect analogous to the upstream excess is possible. 
At $K=9$, the ordering reverses (191 versus 261). 
The late downstream minima are descriptive observations. 
Evidence for a systematic shift is limited.

\clearpage

\subsection{How does ensemble size affect local flux error?}
We compare $\Delta E=E_{\rm local,cal}-E_{\rm local,orig}$ 
on the same cells and realizations. \\
With all 16 inputs, 
equating the model count to the number of accepted LES realizations 
gives $\Delta E=0.205$ [0.132, 0.276], 
compared with 0.189 [0.105, 0.272] using eight model draws. 
\linebreak
We recompute covariances within every model subset 
and average absolute differences across subsets before pooling.

To separate the effects of the two sample sizes, 
we restrict the comparison to the 14 inputs with eight LES realizations. 
For each of 1,000 selections per input, we independently permute model and LES members, 
retaining the first requested number from each. 
The two model variants share member indices. 
We retain the same selections across scalar runs and times. 
We average the numerator and denominator separately before dividing. 
Intervals for this subset use 10,000 paired resamples of the 14 inputs.

\panel{59mm}{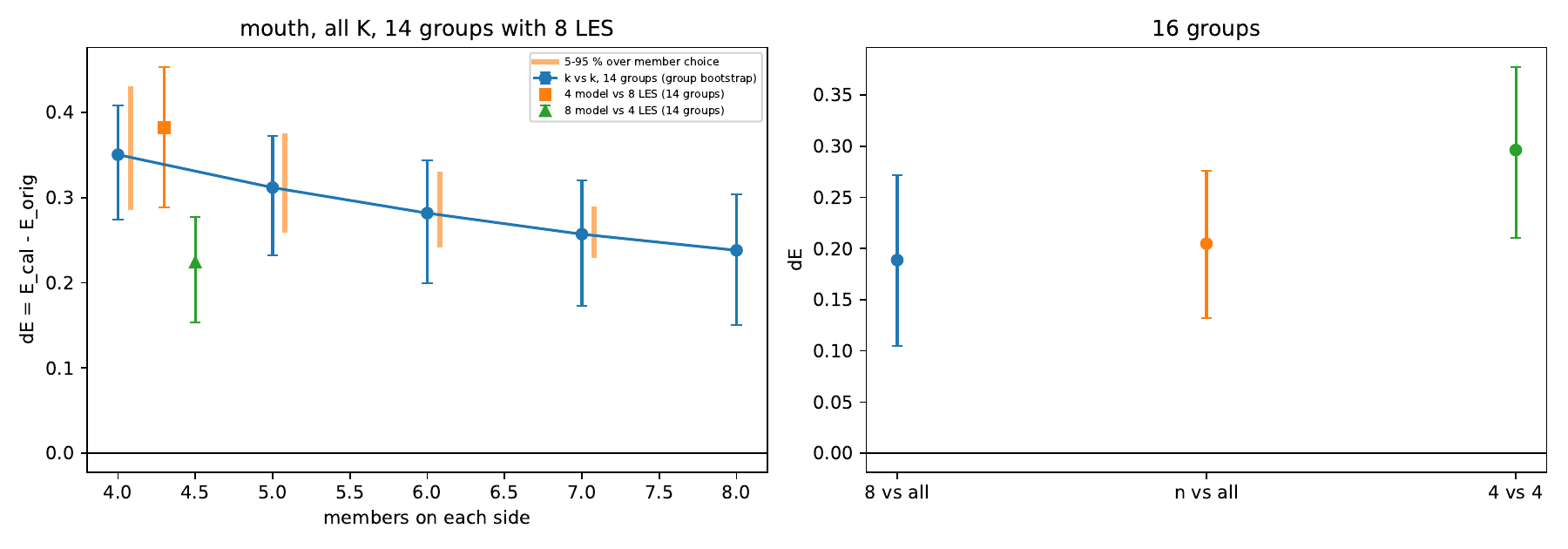}
{Change in empirical local error after calibration. 
\\
Left: matched and unequal sample counts on the same 14 inputs. 
\\
Orange ranges show the 5th--95th percentiles over member selections, distinct from flow bootstrap intervals. 
\\
Right: all 16 inputs with eight, matched, or four model draws and the indicated LES counts.
\label{fig:localsize}}

The pooled change was positive in all 1,000 selections for each sampled design.
\\ 
With eight members on both sides, $\Delta E=0.238$ [0.150, 0.304]. 
Reducing only the model count to four raises it to 0.382 [0.288, 0.454]. 
Reducing only the LES count to four gives 0.224 [0.154, 0.277]. 
The corresponding paired changes from the eight-versus-eight result are 
$+0.144$ [0.130, 0.162] and $-0.014$ [$-0.028$, 0.005]. 
The magnitude is particularly sensitive to the number of model draws.

\paragraph{An internal LES comparison.}
For each of the 14 inputs we also evaluated all 35 disjoint 
four-versus-four partitions of LES, 
using each half in turn as reference. \\
The pooled discrepancy between halves is $1.126$ [$1.050$, $1.197$]. 
With four members per side, the original model scores $1.058$ and the calibrated model $1.409$. 
Their paired differences from the LES split result are 
$-0.068$ [$-0.099$, $-0.022$] 
and $+0.283$ [$0.187$, $0.371$]. 
\\Thus, a generator with attenuated covariance can score better 
than another LES subset on this metric. 
The empirical error measures differences between finite-sample covariances. 
\\It cannot by itself rank the underlying velocity--concentration dependence.

\clearpage

\section{Discussion}
\subsection{What can be learned from velocity observations?}
The gain in B is a comparison of fitted predictors. 
Using uncalibrated B already gives a large reduction, 
so rescaling alone cannot explain the gain. 
The available slices include the contemporaneous velocity. 
Determining how much information earlier slices add 
would require a comparison with an otherwise matched current-only model. 
A prediction made before the target time 
would instead require an earlier observation cut-off.

The synthetic histories in the validation comparison address a different question. 
Sampling a~velocity history independently of the target 
may improve an approximation to the marginal distribution. 
Even a perfect sampler cannot identify 
which random forcing occurred in that target from the~prescribed inputs alone.

\subsection{Choosing a model for a physical quantity}
Forecasting local exceedance probability 
requires an accurate marginal law at the relevant sensor. 
Forecasting the spatial range of an exceedance requires dependence across sensors. 
An application concerned with gradients requires the distribution of short-distance increments. 
The numerical example of two adjacent cells makes this distinction exact, 
and the measured structure functions show that it matters in the trained models.

The single-pass ensemble is faster. 
Diffusion better matches short streamwise increments, 
where the variogram score shows the largest contrast. 
Both models underestimate the spread of cavity-mean concentration relative to prediction error. 
For fluxes, averaging before taking absolute differences allows local errors to cancel. 
Evaluating transport therefore requires a choice of scale 
as well as a~check of the amplitudes and correlation underlying the covariance.

\subsection{Limits of inference}
All results concern one cavity geometry and a numerical reference. 
The inlet response checks and superposition test solver consistency. 
They cannot confirm convergence with grid resolution refinement, 
spanwise extent or subgrid closure. 
The findings about scalar mixing are conditional on the diffusivity and inlet forcing. 
Tests at other Schmidt numbers or against measurements would address different questions.

Here $Sc=0.08$ implies molecular diffusivity is 12.5 times the kinematic viscosity. 
Molecular diffusion can smooth scalar contrasts at scales where velocity still fluctuates appreciably. 
A model's agreement with the simulated concentration spectra at this diffusivity gives limited guidance about sharper scalar gradients at higher $Sc$. 
One-cell increments are particularly sensitive to discretization and numerical diffusion. 
We interpret them as tests of agreement on the stored grid. 
Independent resolution and spanwise sensitivity studies 
would be required to infer converged physical small-scale statistics.
The snapshots also leave an open temporal question. 
A generator could reproduce the correct spatial distribution 
at every requested time while drawing an unrelated plume at the next time. 
Evaluating transport trajectories would require jointly sampled histories 
and diagnostics of temporal correlation. 
The present snapshot protocol does not support a claim about such histories.

Finally, the 16 repeated configurations limit resolution for estimating 
both the attainable score and the fluxes. 
The bridge has only two inlet shapes. 
Resampling flow groups preserves dependence among the scalar runs and times 
within a group. 
It cannot quantify the variability of training a~new generator or replace a wider sample of flow conditions.

\clearpage

\section{Conclusions}
For task A, the ratio of pooled concentration CRPS 
to its estimated conditional reference is $1.087$ [$1.058$, $1.124$] 
on 16 repeated inputs and is stable under equal weighting of flows. 
The direct ensemble reaches $1.091$ on those inputs. 
Its streamwise variogram score is 47\,\% higher in the channel 
and 28\,\% higher in the cavity. 
Matching ensemble sizes preserves the large differences in short-distance increments.

For task B, observing the current and earlier fields of velocity 
reduces in-distribution CRPS by 70.1\,\% relative to A. 
Neither approximate synthetic history 
produces a comparable gain on validation cases. 
The result quantifies reconstruction with information about a particular realization.

For task C, marginal calibration brings the pooled mouth flux 
close to LES through compensation between excess velocity amplitude and weak coupling. 
A positive discrepancy at the upstream edge continues across the joint space--time test. 
Departures near the downward flux minima at $K=29$ and 59 
are significant only within individual snapshots. 
The mean profile improves while the empirical local error increases. 
Sensitivity to model sample count limits using this local error to measure coupling.

\section*{Data, evaluation and reproducibility}
The turbulent dataset~\cite{dataset} follows The Well format~\cite{ohana2024} 
and includes benchmark evaluation code.
In the turbulent benchmark, \texttt{evaluate\_well.py} computes the ordinary scores. 
The reference score ratio requires \texttt{irreducible\_floor.py} with the original test runs and accepted repetitions. 
The distributed residual-diffusion samples cover the 110 repeated cases. 
The paired comparisons and flux diagnostics additionally require 
the corresponding model ensembles and simulation fields. 
The additional analyses use 
\texttt{stats\_ABC.py}, 
\texttt{physics\_check\_qc.py}, and 
\texttt{flux\_stats.py}. 
The main and repeated-input test results overlap, 
so their results are statistically dependent. 
Repeated-input diagnostics use 
\texttt{extra\_A.py}, 
\texttt{extra\_C.py} and 
\texttt{stats\_extra.py} 
with common bootstrap draws (seed 20261223). 
The paired controls use 
\texttt{tri\_compute.py} and \texttt{tri\_stats.py} 
(seeds 20261225 for member selection and 20261226 for the 14-input bootstrap). 
These analysis scripts, 
and the model ensembles other than the residual-diffusion samples for the repeated inputs, are not part of the dataset.

\begin{table}[H]\centering\small
\begin{tabularx}{\linewidth}{@{}lXX@{}}\toprule
Model & Conditioning and output & selection and sampling\\\midrule
A, diffusion & Prescribed inputs to $C$ & Regression epoch 1, 24 Heun steps, $\gamma=1$\\
A, direct & Same inputs with multiscale noise to $C$ & Update 20,000 of 80,000, one pass per draw\\
B & Additional observed velocity slices to $C$ & Validation multiplier 1.45\\
C & Prescribed inputs to $(C,u_x,u_y,u_z)$ & Validation multipliers $(1.15,1.60,1.60,1.10)$\\\bottomrule
\end{tabularx}
\caption{Main benchmark configurations. All use eight draws at evaluation. B and C use residual diffusion. The chaining control uses unscaled residuals.}
\end{table}
The start-up controls use separate datasets \texttt{dataset\_v1} and \texttt{dataset\_v1B}. 
Reproducing the transition study also requires the supplementary training data 
and fine-tuned model.
\paragraph{Acknowledgements.}
The computations were performed on the HOP/TEN computing
infrastructure at the Faculty of Mechanical Engineering,
Czech Technical University in Prague, supported by the project
\emph{Development of infrastructure facilities for PhD
programs at CTU} (Reg.~No.~CZ.02.01.01/00/22\_012/0006347)
under the Johannes Amos Comenius Programme.

The flow calculations use PeriodicShiftLBM by Štěpán Müller~\cite{psl_code}. 
We thank Adam Bednář for working with the same data and tasks and for discussions of time-stepping approaches.

\clearpage

\appendix
\renewcommand{\thesection}{S\arabic{section}}
\section{Numerical configurations for the control experiments}
\subsection{Three numerical experiments}
\begin{table}[H]\centering\small
\begin{tabularx}{\linewidth}{@{}lXXX@{}}\toprule
 & Fixed history & Variable inlet & Turbulent inflow\\\midrule
Velocity forcing & Uniform & Prescribed shape & Profile plus random modes\\
Reference length & Duct height, 200 cells & Cavity depth, 100 cells & Channel height, 98 cells\\
Reynolds number & $10^6$ nominal & 50--1,100 & 2,750--7,340 in the core (rounded)\\
Span & 200 cells, walls & 200 cells, walls & 64 cells, periodic\\
Lattice viscosity & $10^{-5}$ & $5/\Rey_h$ & $8\times10^{-4}$\\
Scalar release & Start-up & Start-up & After two flow-throughs\\
Stored times & 20 & 20 & 60\\
Internal source & None & None & Optional\\\bottomrule
\end{tabularx}
\caption{Reference quantities differ across experiments. 
All use molecular diffusivity 0.01 in lattice units and a stored plane of $400\times200$ cells. 
\\
The table excludes supplementary perturbation and transition simulations.}
\end{table}

\paragraph{Fixed history.}
The simulation uses a nominal duct-height Reynolds number of $10^6$ 
and a Péclet number of $10^3$. 
Subgrid and grid dissipation dominate the unresolved boundary layers. 
The effective Reynolds number is uncertain, and local Mach numbers reach about 0.4. 
The reference below tests recovery of the discrete solver response. 
It provides no independent validation of accuracy in physical terms.
The inlet speed is 0.05 in lattice units. 
We store a snapshot every 1,000 steps through step 20,000, 
covering about 2.5 bulk flow-throughs---each inlet concentration acts on the same evolving velocity field. 
Fixing the history therefore leaves room for substantial temporal variation.

\paragraph{Variable inlet.}
We keep the mean speed $U=0.05$ and cavity depth $h=100$ fixed. 
Varying viscosity changes $\Rey_h=Uh/\nu$ while $\mathrm{Pe}_h=Uh/D=500$ stays fixed. 
The Schmidt number $\nu/D$ falls from 10 to about 0.45. 
No subgrid model is used in the interior. 
An absorbing layer occupies the downstream end of the stored domain beyond column 380. 
In both start-up studies, the index $t$ in tables denotes lattice steps.

\paragraph{Turbulent inflow.}
Section~\ref{sec:inflow} gives the configuration.

\clearpage

\section{Fixed flow provides an exact reference}
\label{sec:fixed}
\subsection{An independent check of the discrete operator}
The first experiment fixes the velocity history, 
starts with zero scalar 
and imposes a time-independent inlet vector $c$ on 98 active cells. 
With no internal source, the discrete solution on the stored plane at time $t$ is
\[
  C_t=G_t c=\sum_{j=1}^{98}c_jG_t e_j ,
\]
where $e_j$ imposes a unit concentration on cell $j$ alone. 
The 98 simulations supply every column of $G_t$ at all 20 snapshots. 
Direct simulations of 465 additional profiles test 
whether combining these columns reproduces the numerical solver.
With zero initial concentration, linear boundary data and fixed transport parameters, 
the only varying input is $c$. 
Velocity, pressure, and the mask agree across all 98 basis runs. 
This check is essential 
because a changing flow would change the columns of the response operator.

\panel{62mm}{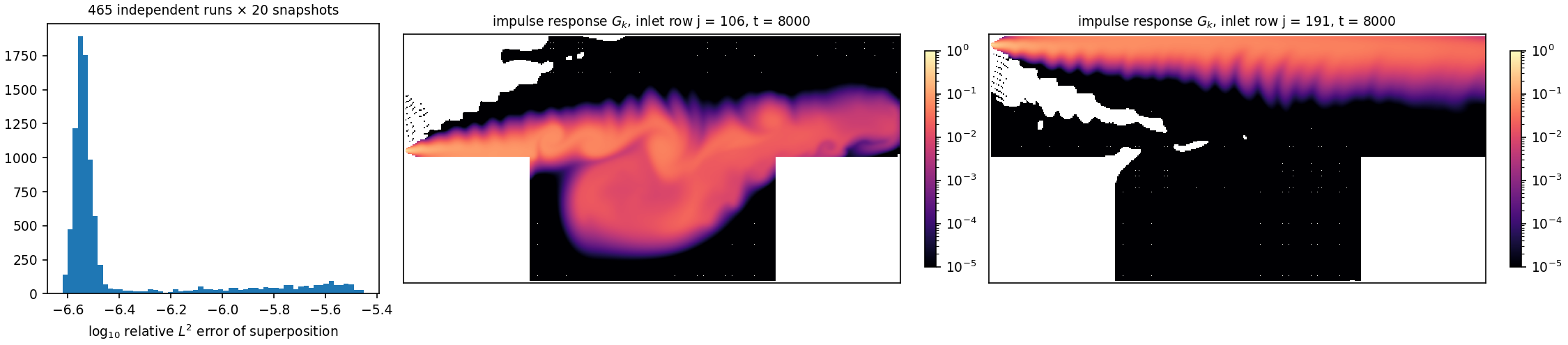}
{Superposition error against direct simulation (left) and two responses to individual inlet cells after 8,000 lattice steps. 
The logarithmic color scale resolves the weak signal inside the cavity.
\label{panel2}}

Across the $465\times20$ direct comparisons in Fig.~\ref{panel2}, 
the median relative $L^2$ discrepancy is $2.9\times10^{-7}$, 
and the maximum is $3.5\times10^{-6}$. 
The check tests the basis construction against separate solver runs. 
Subsequent comparisons with fields constructed using that basis measure agreement 
with the discrete map. 
In particular, a fitted operator can agree with the basis more closely than the basis agrees with an independent simulation.

\subsection{Designing inputs that expose the map}
A narrow plume samples a small interval of release heights. 
A smooth profile excites mainly the lowest spatial modes. 
We combine Gaussian plumes, 
smoothed top hats, 
transformed Gaussian random fields 
and low-degree Bernstein polynomials. 
Sums of two to four plumes are reserved for a~test of compositional generalization.

We link profiles $c_i,c_j$ whenever $\|c_i-c_j\|_2/\sqrt{98}<0.02$ 
and assign connected components to a~common split. 
This controls near-duplication under the specified distance. 
The four fitting families supply 1,280 training, 160 validation and 160 test profiles. 
The separate test of summed plumes contains 398 profiles. 
The training matrix has rank 98 and a condition number of approximately $1.2\times10^4$. 
\\
Thus every discrete inlet direction is represented, 
although the weakest direction is much more sensitive to noise than the strongest.

\clearpage

\subsection{Why the number of examples matters}
For samples stored as columns, let $X\in\mathbb R^{98\times N}$ 
collect the inlet profiles 
and let $Y_t=G_tX+E_t$ collect the fields. 
The perturbation $E_t$ represents rounding or deliberately added noise. 
Ridge regression~\cite{hoerl1970} gives
\[
 \widehat G_t=Y_tX^\top(XX^\top+\lambda I)^{-1}.
\]
For $\lambda>0$, substitution gives the exact decomposition
\[
 \widehat G_t-G_t=-\lambda G_t(XX^\top+\lambda I)^{-1}
           +E_tX^\top(XX^\top+\lambda I)^{-1}.
\]
In a left singular direction of $X$ with singular value $\sigma_i$, 
the recovered signal is multiplied by $\sigma_i^2/(\sigma_i^2+\lambda)$ 
and noise enters with gain $\sigma_i/(\sigma_i^2+\lambda)$. 
As $\lambda$ tends to zero, the gain approaches $1/\sigma_i$ for nonzero directions. 
This is the conditioning problem familiar from discrete inverse problems~\cite{hansen1998}. 
A penalty can improve accuracy by attenuating unstable directions 
while also discarding some true response.

\panel{64mm}{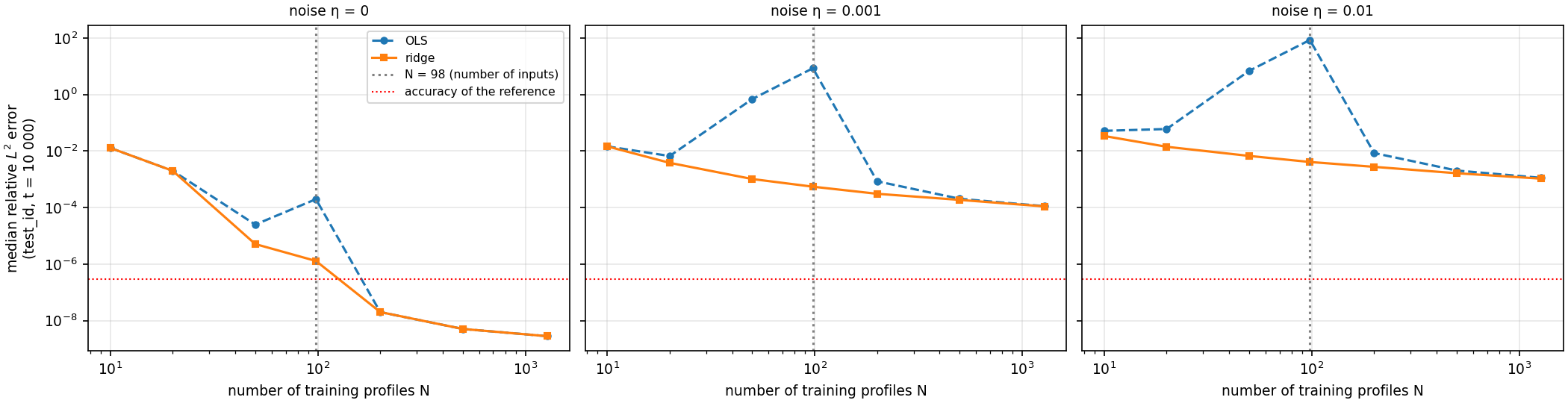}
{Median relative error at step 10,000 against the number of training profiles. 
\\
The curves summarize three training subsets at each size. The input dimension is 98.
\label{panel3}}

The curves in Fig.~\ref{panel3} illustrate a regime change. 
As in studies of interpolation thresholds~\cite{belkin2019}, 
the strongest instability here occurs near the interpolation threshold. 
At $N=98$ and a reported relative Gaussian noise level of $10^{-2}$ in the training fields, the median relative error is 85 for ordinary least squares and $4.1\times10^{-3}$ for ridge. 
Here 85 is a dimensionless ratio, or 8,500\,\%. 
The result concerns this deliberately ill-conditioned fitting experiment. 
It does not characterize the ordinary least-squares fit with the full training set.

At $N=1,280$ and the same noise level, 
both methods achieve a median of $1.1\times10^{-3}$. 
Ridge with $\lambda/\sigma_1^2=10^{-5}$ reduces the maximum error by a factor of 2.7. 
The tail change is useful even when a median comparison suggests little benefit. 
With no added noise, both fits recover the full-data response 
to approximately single-precision accuracy.

\clearpage

\subsection{Does the network learn superposition?}
The competing U-Net~\cite{ronneberger2015} minimizes squared error over fluid cells. 
It uses four resolution levels, two residual blocks per level, and attention at the coarsest level. 
We train for 30,000 updates with AdamW, 
batch size 16, and peak learning rate $2\times10^{-4}$.
The network receives the inlet vector and a time embedding. 
Spatial channels encode the fluid mask, coordinates and the profile repeated along the streamwise direction. 
A single network predicts the requested snapshot, 
whereas ridge fits a separate map at each time.

\begin{table}[H]\centering\small
\begin{tabular}{lcc}\toprule
Estimator & In distribution & Sums of plumes\\\midrule
Five nearest neighbours & 0.15 / 0.12 / 0.12 & 0.22 / 0.16 / 0.15\\
U-Net & 0.0046 / 0.0045 / 0.0067 & 0.0048 / 0.0051 / 0.0067\\
Ridge, range across times & $(1.0$--$1.1)\times10^{-7}$ & $(1.0$--$1.1)\times10^{-7}$\\\bottomrule
\end{tabular}
\caption{Median $\|\widehat C-C\|_2/\|C\|_2$ on the first 96 profiles 
of each test set at 2,000, 10,000 and 20,000 steps. 
U-Net entries average the medians of six training seeds.}
\end{table}

An accurate prediction on a sum of plumes does not establish that the learned function $f$ is linear. 
At a fixed time, we can test the model without any simulation target. 
Define
\[
 H_a=\frac{\|f(ac)-a f(c)\|_2}{\|a f(c)\|_2},\qquad
 A=\frac{\|f((c+d)/2)-(f(c)+f(d))/2\|_2}{\|f((c+d)/2)\|_2}.
\]
The norms pool 96 inputs for homogeneity and 48 pairs for midpoint additivity. 
At the final time, $H_{0.5}=0.0047$ and $A=0.0043$, whereas $H_2=0.115$. 
Doubling the amplitude pushes about two-thirds of the profiles beyond the training maximum. 
The linear estimator satisfies both identities up to rounding.

\panel{56mm}{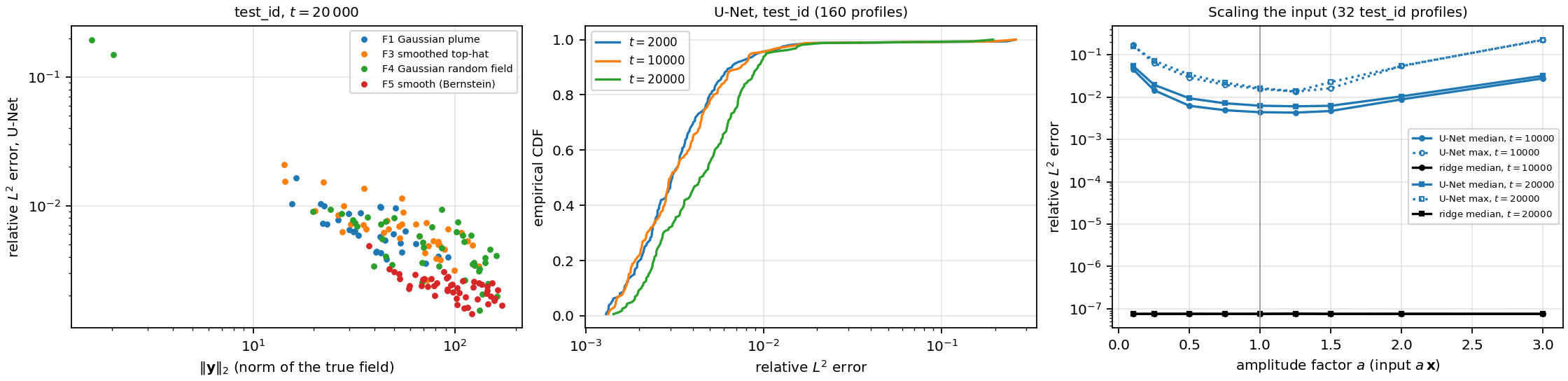}
{Errors in the fixed-flow study. Left, relative error against field norm at the final time.\\
 Center, the empirical error distribution. Right, an amplitude sweep on 32 test profiles.
 \label{panel4}}

The two ends of the amplitude sweep in Fig.~\ref{panel4} fail differently. 
At small amplitudes, a residual absolute error is large relative to the weak signal. 
At large amplitudes, extrapolation violates homogeneity. 
The median relative error reaches 4.6--5.5\,\% at a factor of 0.1 and 2.8--3.2\,\% 
at a~factor of three. 
Reporting only the errors on held-out sums would miss both effects.

\clearpage

\section{Variable flow and extrapolation}
\label{app:variable}
\subsection{Two ways to leave the training distribution}
We now predict $(u_x,u_y,C)$ from two inlet profiles, $\Rey_h$ and time. 
The velocity shape is a mixture of a constant and a normalized beta profile on the aperture coordinate $\xi\in(0,1)$,
\[
 u_{\rm in}(\xi)=U\left[1-w+w\frac{B(\xi)}{\avg B}\right],\qquad
 B(\xi)=\xi^{a-1}(1-\xi)^{b-1}.
\]
The aperture average $\avg B$ keeps the flux fixed. 
We exclude peak speeds above $2.5U$. 
In distribution, $w$ ranges from 0 to 1 and $a,b$ from 1 to 4 with $|a-b|\le2$. We draw $\Rey_h$ log-uniformly between 50 and 800. 
The scalar inlet comes from the four fitting families of Appendix~\ref{sec:fixed}.

\panel{59mm}{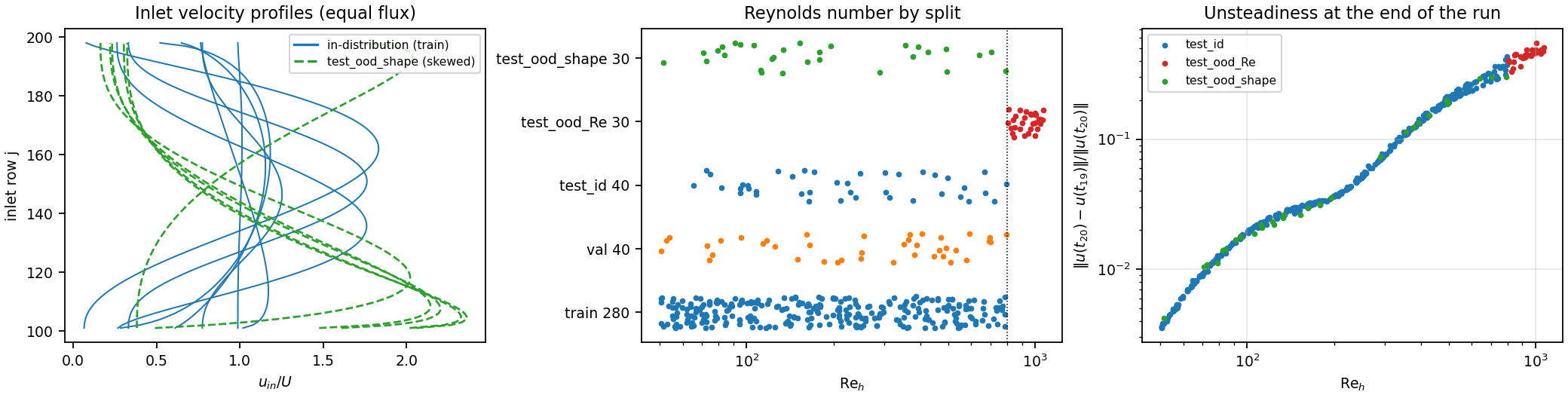}
{Velocity profiles in training and in the withheld shape family (left), 
Reynolds numbers across splits (center), 
and the change in velocity between the final two stored times (right).
\label{panel5}}

Of the 420 runs summarized in Fig.~\ref{panel5}, 
280 train the predictors, 40 select checkpoints, and 40 test interpolation. 
Eight of these 40 test cases share a scalar profile with a training run under different flow conditions. 
Two additional sets of 30 runs each test one change at a time. 
The first uses $800<\Rey_h\le1100$ and the usual profile family. 
The second keeps the original Reynolds range and sets $2.3\le |a-b|\le3$ and $0.6\le w\le1$. 
This second change alters the distribution of both skewness and mixture weight.

\subsection{Error relative to a time-dependent reference}
A common background flow makes the total field norm a poor measure of the signal to be learned. 
We therefore score the velocity pair and the concentration separately using
\[
 e_t=\frac{\|\widehat y_t-y_t\|_2}{\|y_t-\bar y_t^{\,\rm train}\|_2},
\]
with fluid-cell norms and a training mean specific to each time. 
Predicting that mean gives $e_t=1$. 
The change of denominator precludes a direct numerical comparison with Appendix~\ref{sec:fixed}.
The denominator can be small for fields close to the training mean. 
Thus, a large anomaly error does not, by itself, imply a large absolute discrepancy. 
We report medians across runs and use root-mean-square (RMS) differences separately to study predictive spread.

\clearpage

\subsection{Point prediction and the diffusion mean}
The regression and denoising networks share a four-level U-Net architecture with 64, 128, 256 and 256 channels. 
The two 98-component inlet profiles and standardized $\log\Rey_h$ enter a vector embedding together with time. 
Spatial inputs supply the profiles broadcast along the channel, the mask, coordinates, and standardized Reynolds information. 
Target channels are standardized over training fluid cells.

Regression minimizes squared error. 
The diffusion model denoises all three channels together using the EDM formulation~\cite{karras2022}, with $\sigma_{\rm data}=0.5$ and $\ln\sigma\sim\mathcal N(-1.2,1.2^2)$. 
Both are trained for 30,000 updates with AdamW~\cite{loshchilov2019}, batch size 16 and peak learning rate $2\times10^{-4}$. 
The diffusion prediction averages eight draws using a Heun sampler with 16 noise levels. 
Each approach is trained with five seeds.

\begin{table}[H]\centering\small
\begin{tabular}{lcccc}\toprule
&\multicolumn{2}{c}{Velocity}&\multicolumn{2}{c}{Concentration}\\
\cmidrule(lr){2-3}\cmidrule(lr){4-5}
Test inputs & U-Net & Diffusion mean & U-Net & Diffusion mean\\\midrule
In distribution & 0.042 & 0.049 & 0.026 & 0.043\\
$800<{\rm Re}_h\le1100$ & 0.397 & 0.606 & 0.302 & 0.366\\
Unseen profile shapes & 0.100 & 0.089 & 0.145 & 0.140\\\bottomrule
\end{tabular}
\caption{Final snapshot at 20,000 steps. Entries are median anomaly errors averaged over five training seeds. The diffusion prediction averages eight samples.}
\end{table}

\panel{69mm}{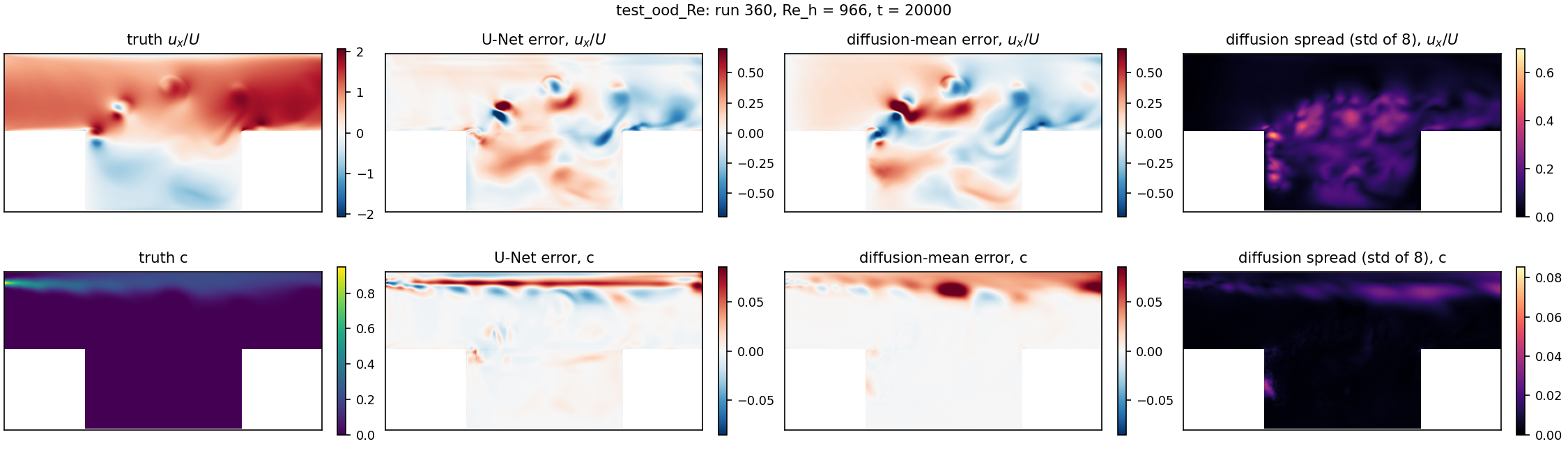}
{Held-out run at $\Rey_h=966$ and 20,000 steps. 
The rows show streamwise velocity and concentration. 
The columns compare the simulated field, regression error, diffusion mean error, and the spread of diffusion draws.
\label{panel6}}

The largest deterioration occurs at higher Reynolds numbers. 
For the U-Net, the median velocity error grows 
from 0.103 at step 2,000 to 0.397 at step 20,000. 
Concentration error grows from 0.038 to 0.302. 
Each prediction starts from the prescribed inputs, 
so accumulated rollout error cannot explain this trend. 
At late times (Fig.~\ref{panel6}), the model misses unsteady structures near the shear layer. 
For withheld shapes, the diffusion mean has slightly lower final errors than regression. 
Without paired intervals, the small difference provides limited evidence about their ordering.

\clearpage

\subsection{Can spread identify unreliable forecasts?}
The eight diffusion draws vary even when the simulator has a reproducible output for a prescribed input. 
This variation might still rank difficult cases. 
For run $i$, let $E_i$ denote the spatial RMS error of the ensemble mean and $S_i$ the square root of the spatial mean of the cellwise sample variance. 
We examine three questions. 
\begin{itemize}
\item
Does $S_i$ rank the errors? 
\item 
Is it of the same magnitude as $E_i$? 
\item
How often does the simulated value lie within two local sample standard deviations of the ensemble mean?
\end{itemize}

\begin{table}[H]\centering\small
\begin{tabular}{@{}lccc@{}}\toprule
Test set & Two-spread coverage & Median $E_i/S_i$ & Spearman correlation\\\midrule
In distribution & 96 / 88\,\% & 0.71 / 1.01 & 0.89 / 0.86\\
Higher $\Rey_h$ & 70 / 81\,\% & 1.59 / 1.52 & 0.37 / 0.93\\
Skewed profiles & 59 / 66\,\% & 2.24 / 2.17 & 0.75 / 0.68\\\bottomrule
\end{tabular}
\caption{Velocity / concentration at 20,000 steps, averaged over five training seeds. 
Coverage counts fluid cells. 
The correlation is computed across runs. 
Two-spread coverage is an empirical diagnostic without a universal nominal level.}
\end{table}

\panel{64mm}{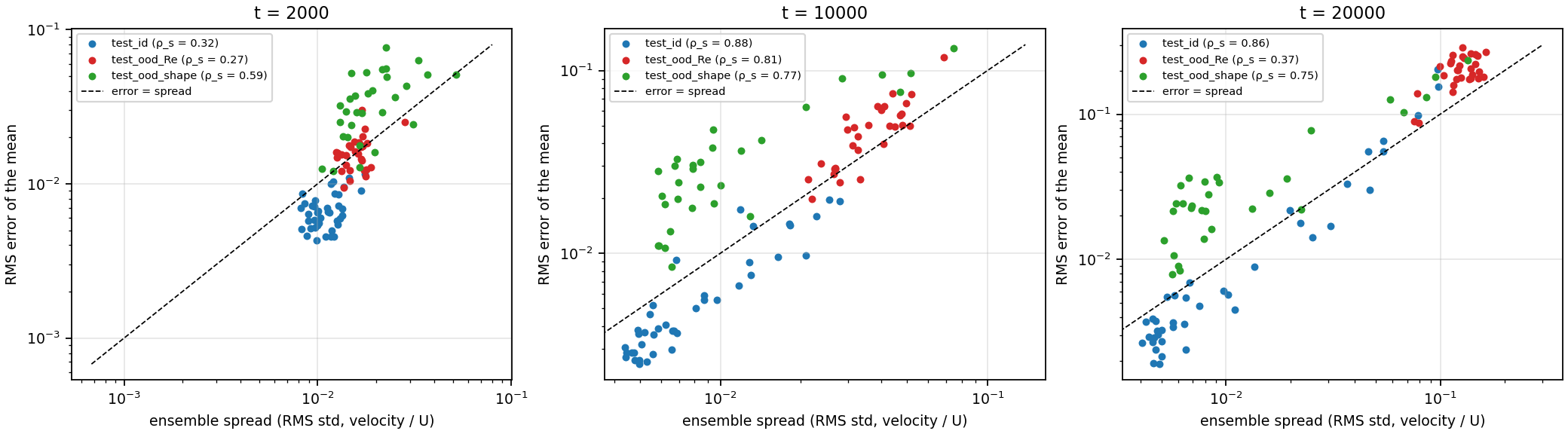}
{RMS velocity error versus ensemble spread for one training seed. 
Each point is a simulation. 
Above the diagonal, error exceeds spread. 
The five-seed summaries in the table need not coincide with this example.
\label{panel7}}

Figure~\ref{panel7} illustrates the distinction between ranking and scale. 
At higher $\Rey_h$, the concentration ranking is strong (0.93), 
yet the median error exceeds spread by a factor of 1.52. 
A useful ordering of cases therefore coexists with underestimated error magnitude. 
For velocity in the same runs, ranking also deteriorates. 
A single calibration factor could change the scale but would leave this rank correlation unchanged.

\paragraph{A second source of variability.}
Averaging five independently trained regression networks reduces final in-distribution velocity error from 0.042 to 0.026 and concentration error from 0.026 to 0.022. 
At higher Reynolds numbers, the velocity error stays about 0.38. 
This comparison suggests that a substantial part of the extrapolation error is shared across fits. 
Neither variation across training seeds nor variation across denoising draws directly measures the effect of a new turbulent inflow realization.

\clearpage

\section{Sensitivity and extrapolation towards weaker turbulence}
\label{app:bridge}
\subsection{Two perturbation experiments}
Two experiments separate amplification of small input changes from variation under fixed observed inputs. 
In the variable-flow configuration, a smooth relative inlet perturbation of $10^{-3}$ is amplified in the final velocity by factors of 8, 47 and 220 at $\mathrm{Re}_h=1100$, 1600 and 2400. 
In the LES configuration, we hold the prescribed profiles fixed and vary the random inflow seed. 
Repeating two profiles at four Reynolds numbers with four seeds gives 32 flows. 
Differences are already visible at 1100 and grow with Reynolds number. 
A single critical Reynolds number would obscure the~roles of the profile, forcing and observation time.
The first experiment in Fig.~\ref{panel8} changes an input available to the predictor. 
Strong amplification can make accurate prediction demanding even for a deterministic numerical map. 
The second experiment draws a new inflow fluctuation that the predictor never observes. 
It estimates dispersion conditional on the supplied profiles and parameters.

\panel{63mm}{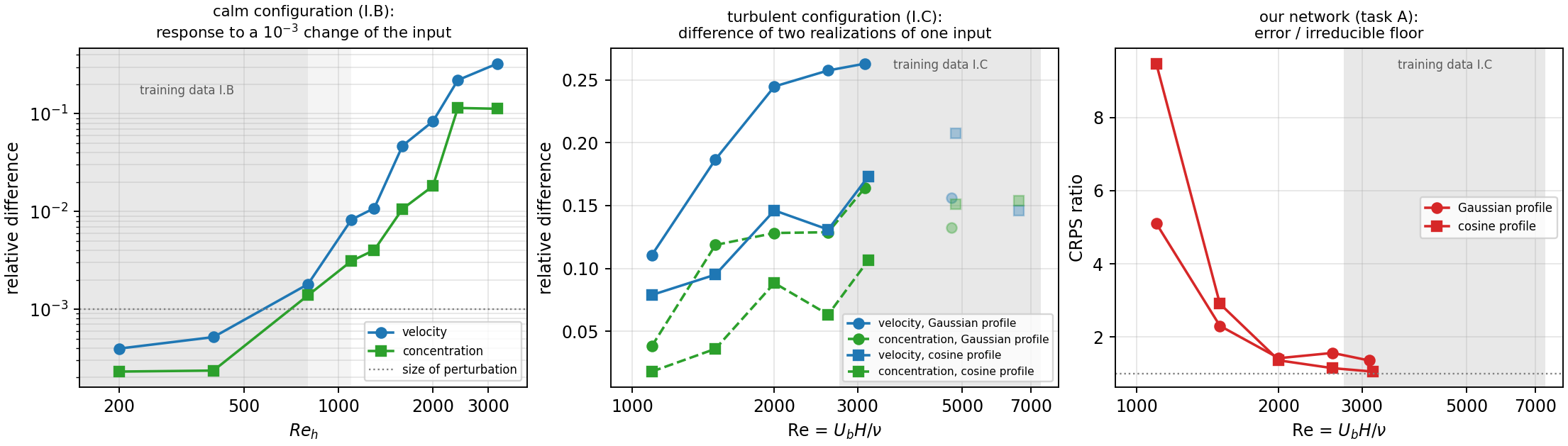}
{Sensitivity to prescribed variations in input (left), differences between realizations with distinct inflow seeds (center), and the ratio of concentration score to estimated conditional reference (right). \\The~bridge uses $\mathrm{Re}=1100$, 1500, 2000, and 2600. The left panel uses cavity depth as the reference length, and the other panels use channel height.\label{panel8}}

The 32 bridge flows were exempt from the core unsteadiness requirement.

The two bridge inputs have Gaussian and cosine profiles of velocity. 
For each profile we compare models at the same four Reynolds numbers, with four independent inflow seeds per configuration. 
The initial model has seen only the higher-Re core during training. 
As the spread of the reference fields contracts, even a small persistent displacement can become large relative to the attainable score.

\subsection{Extending the training range}
We use 200 additional flow realizations stratified over the seven velocity families, with Reynolds numbers from 1,106 to 2,743.
Withholding sine profiles leaves 1,220 scalar runs for training in 180 flows and 137 for validation in 20 flows. 
The original and transitional training data are combined. 
Fine-tuning uses three epochs for the regression network and five for the residual network at a learning rate of $5\times10^{-5}$.

\begin{table}[H]\centering
\begin{tabular}{lrrrr}\toprule
&\multicolumn{2}{c}{Gaussian inlet}&\multicolumn{2}{c}{Cosine inlet}\\
\cmidrule(lr){2-3}\cmidrule(lr){4-5}
$\Rey$ & Initial & Fine-tuned & Initial & Fine-tuned\\\midrule
1100 & 5.10 & 2.86 & 9.47 & 1.93\\
1500 & 2.30 & 2.06 & 2.91 & 1.29\\
2000 & 1.42 & 1.45 & 1.36 & 1.10\\
2600 & 1.56 & 1.69 & 1.15 & 1.09\\\bottomrule
\end{tabular}
\caption{Task A CRPS divided by the estimated floor within each bridge configuration. Each reference uses four realizations. Numerators and denominators both vary between rows.}
\end{table}

\subsection{What improves, and at what cost?}
The clearest improvement occurs at 1,100 for the cosine inlet. 
Its score ratio falls by a factor of about five, from 9.47 to 1.93. 
The improvement for the Gaussian inlet at the same Reynolds number is smaller, and its ratios at 2,000 and 2,600 increase slightly. 
With only four realizations per input, it is difficult to rank small changes. 
The contrast between profiles argues against specifying the useful range by Reynolds number alone.

The higher-Re test score rises from 0.0222 to 0.0225. 
Mean-field RMSE on the repeated set changes from 0.0245 to 0.0254. 
These aggregate changes are small in the reported experiment, but the cavity concentration error at the highest Reynolds numbers increases by 15\,\%. 
Selecting a checkpoint for a particular application should therefore explicitly consider the target region.

The transition study covers two inlet profiles at each Reynolds number. 
The experiment demonstrates that adding data can improve a model at the low end of the range. 
It cannot determine the average benefit over all seven inlet families or locate a universal transition threshold.

\section*{Declaration of generative AI in scientific writing}
During the preparation of this manuscript, the author used OpenAI's GPT-6.3 Astra and Anthropic's Claude Opus 5.5 to help organize the article, draft and edit the English text,  check the interpretation of supplied numerical results and prepare tables and figures from those results.
\\
The author is responsible for the scientific interpretation and the final content of the manuscript.

\end{document}